\documentclass{aa}  

\usepackage{graphicx}
\usepackage{txfonts}
\usepackage[breaklinks=true]{hyperref}
\usepackage[utf8]{inputenc}
\usepackage{amsmath}
\usepackage{textcomp}
\usepackage{amssymb}
\usepackage{multirow}
\usepackage{xcolor}
\usepackage{bm}
\newcommand{\orcit}[1]{\protect\href{https://orcid.org/#1}{\protect\includegraphics[width=8pt]{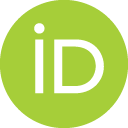}}}

\newcommand{\vz}{$V_Z$}

\newcommand{\rhorz}{$\rho_{R Z}$}
\newcommand{\rhotz}{$\rho_{\phi Z}$}
\newcommand{\rhort}{$\rho_{R \phi}$}

\newcommand{\rgb}{{RGB}}
\newcommand{\yg}{{YG}}

\providecommand{\kms}{\ensuremath{\rm \,km\,s^{-1}}\xspace}

\providecommand{\radius}{\ensuremath{{R}}\xspace}

\providecommand{\kpc}{\ensuremath{\,\rm kpc}\xspace}

\providecommand{\Rsun}{\ensuremath{\,{\radius}_{\odot}}\xspace}

\providecommand{\kms}{\ensuremath{\textrm{km\,s}^{-1}}}

\newcommand\gaia{\textit{Gaia}}

\newcommand\gdrthree{\gaia~DR3}

\newcommand{\rgal}{\ensuremath{R}}

\newcommand{\xgc}{\ensuremath{X}}
\newcommand{\ygc}{\ensuremath{Y}}
\newcommand{\zgc}{\ensuremath{Z}}

\newcommand{\vrgc}{\ensuremath{V_{\text{R}}}}

\newcommand{\vzgc}{\ensuremath{V_{\text{Z}}}}

\newcommand{\vphi}{{\sl $V_{\phi}$}}

\newcommand{\vgal}{\ensuremath{V_{\text{Gal}}}}

\newcommand{\vlos}{{$v_{\rm los}$}} 
\newcommand{\vsun}{{$\bf{v}_\odot$}}

\newcommand{\gaiapvp}{{GC23}}

\newcommand{\gamtilt}{\ensuremath{{\gamma}_{\mathrm{t}}}}
\newcommand{\lv}{\ensuremath{\tilde{l}_{\mathrm{v}}}}

\newcommand{\sigratvert}{$\sigma_{Z}/\sigma_{R}$}
\newcommand{\sigratrad}{$\sigma_{\phi}/\sigma_{R}$}

\title{The vertex deviation and tilt of the Milky Way's velocity ellipsoid:\\
I. young and old giants in \textit{Gaia}~DR3}

\author{ 
S. Khanna\inst{1} \and
L. Chemin\inst{2} \and
R. Drimmel\inst{1} \and
E. Poggio\inst{1} \and
S. Roca-Fabrega\inst{3} \and
J.~A.~S. Hunt\inst{4} \and
Ó. Jiménez-Arranz\inst{3} \and
M. Romero-Gómez\inst{5,6,7} \and
M. Schölch\inst{5,6,7} \and
T. Soler-Terricabras\inst{5,6,7}
}
\institute{INAF - Osservatorio Astrofisico di Torino, via Osservatorio 20, 10025 Pino Torinese (TO), Italy\\    \email{shourya.khanna@inaf.it}  
\and  
Observatoire Astronomique de Strasbourg, Université de Strasbourg/CNRS, 11 rue de l’Université, 67000 Strasbourg, France\and 
Lund Observatory, Division of Astrophysics, Department of Physics, Lund University, Box 118, SE-22100 Lund, Sweden\and 
School of Mathematics \& Physics, University of Surrey, Stag Hill, Guildford GU2 7XH, UK\and 
Departament de Física Quàntica i Astrofísica (FQA), Universitat de Barcelona (UB), C Martí i Franquès 1, 08028 Barcelona, Spain\and 
Institut de Ciències del Cosmos (ICCUB), Universitat de Barcelona, Martí i Franquès 1, 08028 Barcelona, Spain\and 
Institut d'Estudis Espacials de Catalunya (IEEC), c. Esteve Terradas 1, 08860 Castelldefels (Barcelona), Spain}

\begin{document}

\abstract{We present a Bayesian model of the 3D stellar velocity field of the Milky Way disc accounting for observational uncertainties and the full covariance matrix of the observed velocity correlations. Applying this framework to \textit{Gaia} DR3 data, we derive face-on maps of mean velocities, velocity dispersions, and correlation coefficients for a sample of $\sim 14\,000$ Young Giants ($\sim 100$~Myr) and an older sample of $\sim 12.5$~million Red Giant Branch stars ($\gtrsim 3\text{--}5$~Gyr), from which we measure the vertex deviation ($l_v$) and vertical tilt ($\gamma_t$) of the velocity ellipsoid. Using axisymmetric mock catalogues, we assess the impact of observational errors and systematic uncertainties to isolate high-confidence regions of the maps. Within this high-confidence zone, both populations exhibit clear, non-zero vertex deviations of comparable amplitude ($|l_v| \lesssim 25^\circ\text{--}30^\circ$), alongside consistent spatial signatures associated with the outer Lindblad resonance of the Galactic bar ($R \approx 9.7$~kpc). The bar therefore appears to dominate the large-scale in-plane orientation of the velocity ellipsoid. Although the spiral-arm imprint is weaker, its azimuthal and radial variations in $l_v$ may be consistent with a density-wave-like structure sharing the bar's corotation and outer Lindblad resonances, as shown in previous analytical and simulation works. Such a pattern is also compatible with spiral arms driven by invariant-manifold orbits, and does not by itself distinguish between these interpretations. Finally, for the older giants over $6 < R < 12$~kpc, we find a vertical tilt scaling as $\gamma_t = (0.85 \pm 0.04)\arctan(Z/R)$, consistent with a near-spherical alignment of the velocity ellipsoid at and beyond the Solar radius, accompanied by a quadrupole signature in $zV_{z}$ space.} 
\maketitle

\section{Introduction}

The Galactic disc is far from uniform or axisymmetric; instead, decades of observations have revealed distinct non-axisymmetric structures, including a central bar \citep[e.g.][]{Okuda:1977,Binney:1991,blitzspergel91,Weinberg:1992}, spiral arms \citep[e.g.][]{Morgan1953,Christiansen:1952,Georgelin:1976,Taylor:1993,Bland-Hawthorn:2002}, and a warp in the outer parts \citep[e.g.][]{Burke:1957,Kerr:1957,Westerhout:1957,Oort:1958}. Despite their prominence, the exact dynamical nature and lifetimes of these features remains highly debated \citep{BlandHawthorn:2016, Sellwood:2022}. Consequently, it is not fully understood how non-axisymmetric structures influence stellar motions within the Galactic disc, both individually and collectively. Because these time-varying perturbers dynamically evolve and non-linearly couple with one another, isolating their individual kinematic signatures and interpreting the velocity field of the Galactic disc remains one of the modern challenges in Galactic astronomy \citep[see][for a review]{HuntVasilev:2025}.

\begin{figure}
\includegraphics[width=1.\columnwidth]{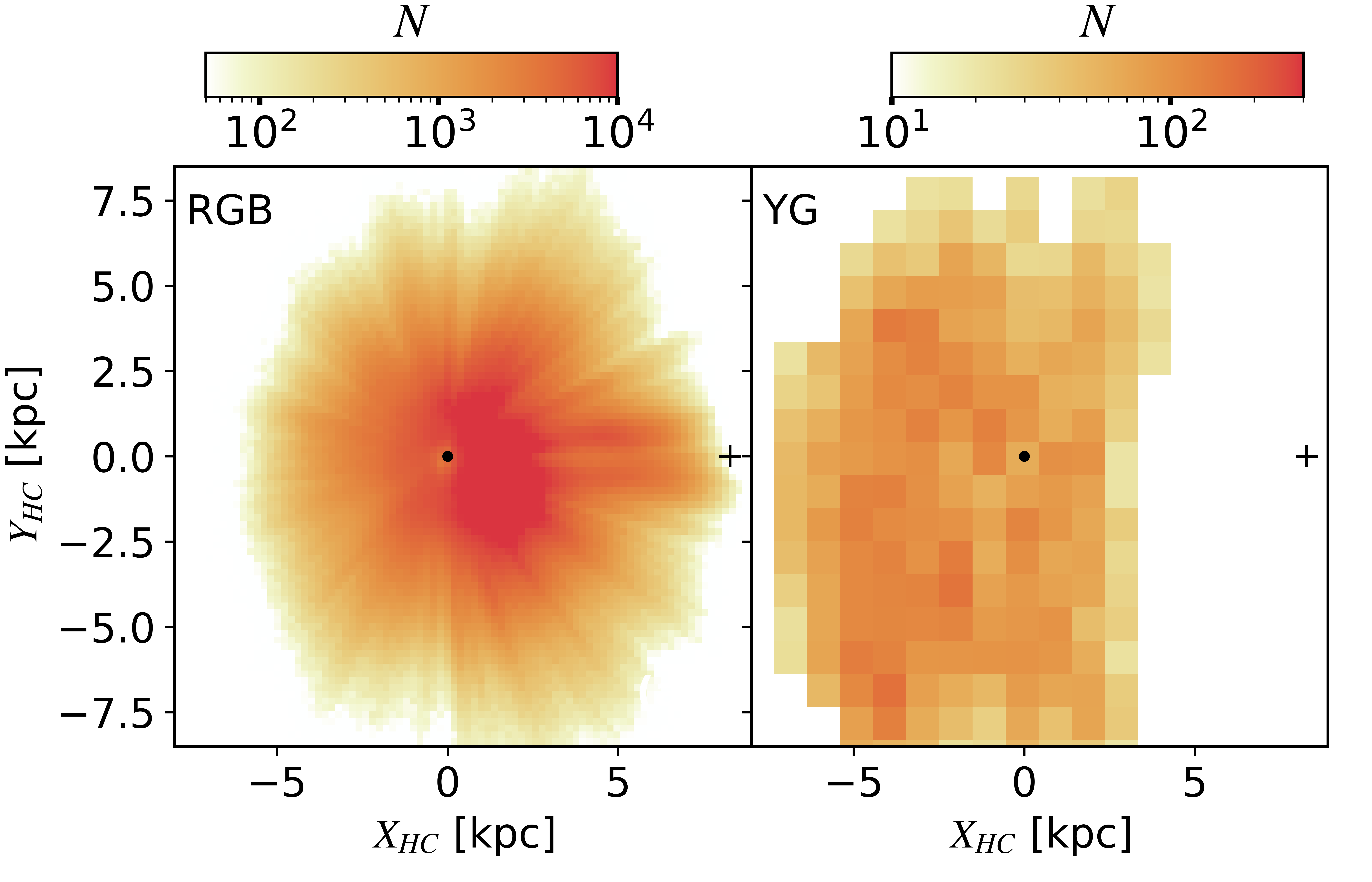} 
\caption{Number density maps of the Red Giant Branch ($|Z|<1$ kpc) and the Young Giant samples shown in heliocentric coordinates. The RGB and the YG are binned in $0.2\times0.2$ kpc and  $1\times1$ kpc wide pixels respectively and here we show only those where the number counts exceed a threshold $N_{min}$ (50 for the RGB stars, and 20 for the YG sample.) The Sun (black dot) and the Galactic center (black cross) are indicated.} \label{fig:ndens}
\end{figure}
\begin{figure*} 
\includegraphics[width=2.\columnwidth]{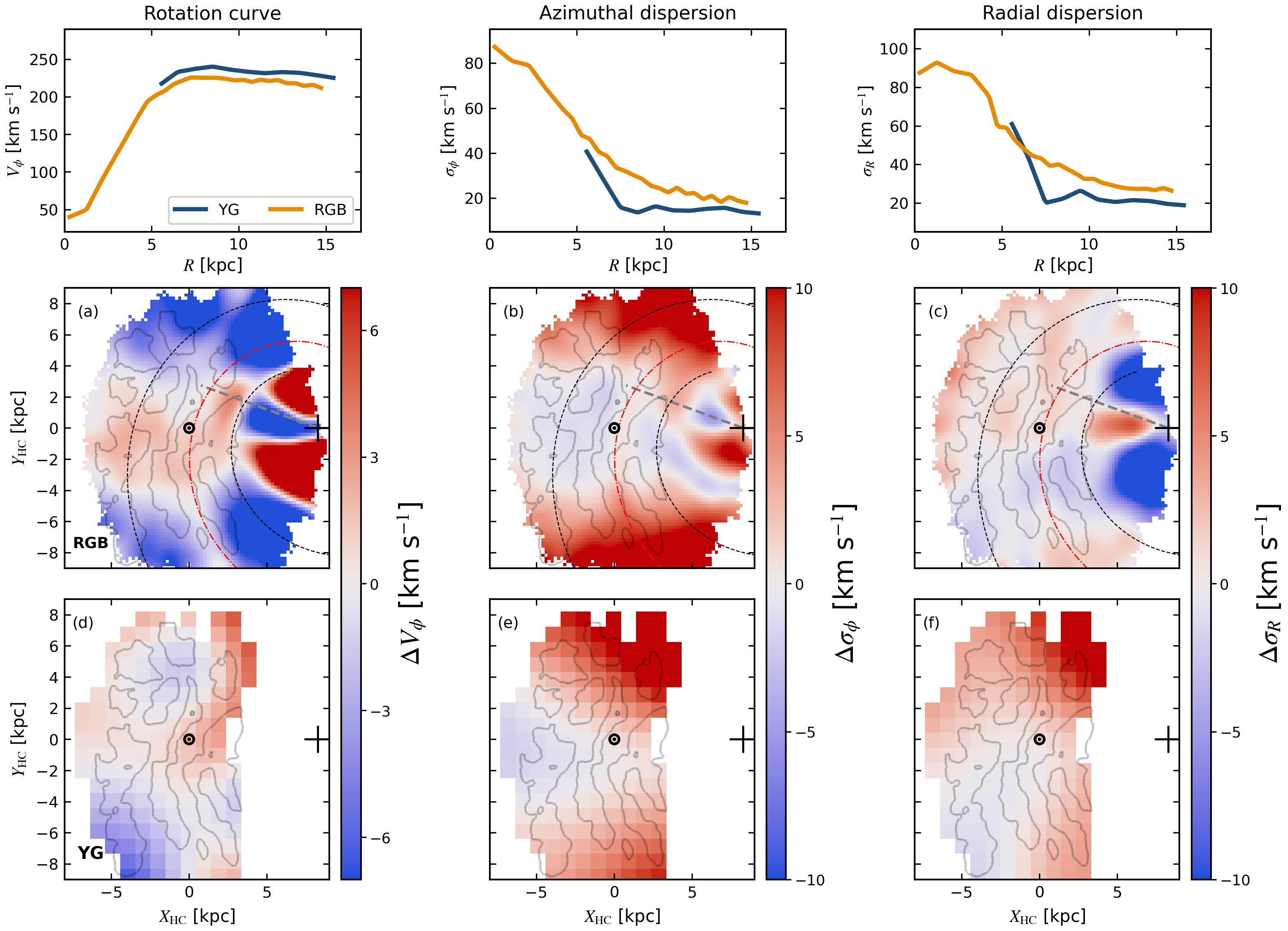} 
\caption{Residual Velocity and dispersion maps of ($\Delta V_\phi, \Delta \sigma_\phi, \Delta \sigma_R$) shown for the RGB and the YG datasets. The top panels show the radial profiles of  ($V_\phi,\sigma_\phi,\sigma_R$) in the azimuthal range of $150^\circ<\phi<210^\circ$ which are used to construct the residual maps. The direction of the bar major axis is shown as a long-dashed grey line with an angle of $20^\circ$ with respect to the GC-Sun direction.} \label{fig:vphi_prof}
\end{figure*}
Our understanding of the Milky Way is currently undergoing a profound revolution driven by data from the \gaia\ satellite, through the publication of high-precision sky-positions, parallaxes and proper motions for well over one billion stars \citep{GaiaCollaboration:2016, GaiaDR2_Brown, GaiaCollaboration:2021release}. Additionally, line-of-sight velocities (\vlos)\footnote{We avoid the traditional term "radial velocities" to avoid confusion with the galactocentric radial velocity, $V_R$.} were published for more than 33 million sources in \gaia\ Data Release 3 \citep[hereafter DR3,][]{gdr3_vallenari}, representing a giant leap forward in mapping the full 6D phase-space coordinates across the Galactic disc \citep[][hereafter \gaiapvp]{Drimmel23_gaia}.

In the central regions of the Milky Way, mapping of the in-plane stellar kinematics has revealed a quadrupolar signature associated with the central bar \citep{Bovy2019, Drimmel23_gaia}. The rotating non-axisymmetric mass distribution of the bar acts as a primary dynamical driver of the Milky Way, redistributing stars, gas and dark matter \citep{Debattista:2000, Binney2008, Hunt:2026}. Furthermore, its influence extends to the outer regions of the disc, significantly perturbing stellar motions in the vicinity of corotation (CR) and the outer Lindblad resonance (OLR) \citep{Monari:2016}, which for the \gaiapvp{} bar are located around galactocenric radii of $R_{\rm CR} = 5.3\,$kpc and $R_{\rm OLR} = 9.7\,$kpc, respectively. However, the bar's impact on the stellar velocity field is not fully understood. Notwithstanding the great advances made possible by \gaia\ data, the most relevant bar parameters (i.e. the pattern speed, orientation and length) remain subjects of ongoing debate \citep{HuntVasilev:2025}, as a consequence of unavoidable observational biases and complex selection effects, primarily caused by high extinction and crowding in the inner regions of the Galaxy \citep{2026oscar_bar}.

In addition to the central bar, the dynamic influence of the spiral arms can induce specific kinematic footprints in velocity space, streaming motions and radial migration \citep{Binney2008, Grand:2016,Hunt:2019,Frankel:2020,Sellwood:2022,Khanna:2022}. However, the exact mechanism governing the origin and persistence of spiral arms in the Milky Way remains highly debated. Proposed scenarios include the classical quasi-static density wave theory \citep{LinShu1964,Lin1969,Shu:2016}, transient spiral arms sustained by swing amplification \citep{Toomre:1981,JulianToomre:1966, Baba:2013, Donghia:2013}, multiple modes with different discrete pattern speeds \citep{Minchev:2012, Sellwood:2014}, and the manifold theory of spiral arms in barred galaxies \citep{RomeroGomez:2007,Athanassoula:2009,soler-terricabras26c,soler-terricabras26a,soler-terricabras26b}. Exacerbating this theoretical uncertainty, no consensus has been reached on the observed geometry of the Galactic spiral arms; different tracers and methodologies can potentially yield discrepant results about the number of spiral arms, their pitch angle, and location in the Galactic disc \citep[e.g.][]{Taylor:1993, Drimmel2000, Levine06, Reid2019, Poggio:2021, Drimmel:2025, Khanna:2025, Poggio:2026}. Although this could reflect intrinsic differences among stellar populations of varying ages, the lack of a precise spiral arm geometry for each population remains a major obstacle to interpreting the observed velocity fields. 

A powerful diagnostic for evaluating different dynamical scenarios lies in the comprehensive mapping of the velocity ellipsoid across extensive regions of the Galactic disc \citep{Vorobyov:2008, BVW2015, Anguiano2018, Dmytrenko:2025, He:2026}. Specifically, with an idealized, perfectly symmetric disc configuration, the vertex deviation -- defined as the angular orientation of the velocity ellipsoid's major axis relative to the Galactic center direction -- is expected to be null throughout the disc \citep{Binney2008}. Consequently, mapping the orientation of the vertex deviation throughout the disc provides a stringent observational constraint for probing non-axisymmetric structures \citep{Roca-Fabrega:2014}, thereby offering potential clues on the dynamical coupling between the spiral arms and vertical perturbations \citep{Masset:1997} and/or the central bar \citep{Monari:2016}.

Likewise, moving away from the midplane the vertical tilt of the velocity ellipsoid helps trace the gradient of the galactic potential and the flattening of the dark matter halo. Successive studies have mapped the tilt from the solar neighbourhood out to larger galactocentric radii finding a near-spherical alignement of the velocity ellipsoid, and a nearly spherical dark matter halo \citep{siebert08,2018A&A...615A..70P,Hagen:2019,2019MNRAS.489..910E,He2026}.

In this contribution, we map the velocity field of two samples of old and young stars from \gdrthree{}, specifically focussing on the velocity ellipsoid and its orientation, namely the vertex deviation and the change in the vertical tilt with respect to the distance from the midplane. The paper is structured as follows: We first describe our young and old stellar datasets in Sec \ref{sec_data}, then in Sec \ref{sec_model} we setup our kinematic modelling and present the resulting kinematic maps (e.g., rotation curve, dispersion ratios) in Sec \ref{sec:kinmaps}. We derive the vertex deviation and the tilt of the velocity ellipsoid in Sec \ref{sec:vertdev}, and explore the effects of systematics and discuss our findings in Sec \ref{sec:discussion}.

\section{Observational Data \& Kinematic modelling}

\subsection{Data }
\label{sec_data}
\emph{Young Giants (YG):} In order to map the very young disc we adopt the catalogue of \citet[][ hereafter P25]{Poggio:2025} where stars are typically $\sim$ 100 Myr old. We also adopt the distance and distance uncertainty estimates ($d,\sigma_{d}$) as provided in their catalogue and retain all sources with \gdrthree{} line-of-sight spectroscopic velocities (\vlos) to give us about 14,000 stars in all.

\emph{Red Giant Branch (RGB):} For the older disc we adopt the vetted \texttt{XGBoost} \rgb{} catalogue of \cite{Andrae:2023} based on \gdrthree{} XP spectra, restricting to those with a finite \gdrthree{} \vlos{} to obtain a sample of about 12.5 million RGB stars. This sample is expected to span a wide range in stellar ages upwards of 3-5 Gyr \citep{2024AJ....167..208W}. For this sample we adopt the photogeometric distances (\texttt{r\_mid\_photogeo}) from \citet{CBJ2021},  and compute the distance uncertainty using the 84th and 16th percentiles such that  
 \begin{equation}\label{eq:distance_error}
        \sigma_d  = (\mathtt{r\_hi\_photogeo} - \mathtt{r\_lo\_photogeo})/2
,\end{equation}
 
Galactocentric stellar positions and velocities were derived from the \gaia\ DR3 astrometry and line-of-sight spectroscopic velocities as described in \gaiapvp{}. Also, as in GC23, the individual heliocentric velocities are transformed to galactocentric velocities by using the galactocentric velocity of the Sun, \vsun, found from the proper motion of SgrA* \citep{Reid2020} and the adopted distance of the Galactic Center as found by the GRAVITY Collaboration \citep{GRAVITY2021}, namely $R_\odot = 8277 \pm 9$(stat) $\pm 30$(sys) pc. This results in a solar velocity with respect to the Galactic centre of
\begin{equation}
{\bf{v}}_\odot =
\begin{pmatrix}
9.3 \pm 1.3  \\
251.5 \pm 1.0  \\
8.59 \pm 0.28 
\end{pmatrix} \kms,
\end{equation} 
Any error in the assumed value of $R_\odot$ will lead to a common systematic error in our derived galactocentric distances and velocities, as discussed below (Sec. \ref{sec:syserrors}). In addition, we assume $Z_\odot = 0$, as done in GC23 (See discussion there for the motivation and impact). 
Meanwhile, taking the $X$ coordinate to be in the direction of the Galactic center, the galactic azimuth angle $\phi={\rm tan}^{-1}(Y/X)$ increases in the anti-clockwise direction, while the rotation of the Galaxy (\vgal{}) is clockwise, with the Galactic anticenter being at $\phi = 180^\circ$. For convenience we also define $\phi' = - \phi + 180^\circ$, which increases in the direction of Galactic rotation and is zero at the Sun's azimuth.

We bin our data in a Cartesian grid such that we restrict to a disc-like sample. For the RGBs we require $|Z| < 1$ kpc to reduce contamination from halo-like stars, and adopt spatial binning of ($\Delta$\xgc, $\Delta$\ygc) = (0.2,0.2) kpc leaving a sample of about 10.8 million stars. This $|Z|$ cut is only applied while computing the vertex deviation and not for the tilt which is computed over slices in \zgc. Instead for the YGs we do not apply a $Z$-cut, since these are clearly already confined to the galactic mid-plane \citep[][see their Fig 6]{Poggio:2025} and also adopt a larger spatial binning of ($\Delta$\xgc, $\Delta$\ygc) = (1.0,1.0) kpc due to the much smaller sample size. For the RGB sample, we require a minimum of $N_{\rm min} = 50$ stars per cell, while for the YGs we adopt a minimum of $N_{\rm min} = 20$ stars. Cells with fewer than $N_{\rm min}$ stars are therefore not considered hereafter. The number density maps of the two populations are shown in Fig~\ref{fig:ndens}. Both samples cover a large area of the disc, though it should be noted that, by construction, the YG sample does not have stars within 5\kpc of the Galactic center.

In GC23 the mean velocities and velocity dispersions were then found. Here we model the velocity distribution for each cell in the grid as a 3D Gaussian ellipsoid. The observed velocity distribution is in any case the convolution of the local stellar velocity ellipsoid and the correlations resulting from the correlations between the observables. As in GC23, for the set of input observables $(\alpha, \delta, d, \mu_\alpha^*, \mu_\delta, v_{los})$, we assume that the initial covariance matrix for the observational uncertainties for any source is:
\begin{equation}\label{eq:cov}
    \Sigma_{ICRS} = 
\begin{bmatrix}
0 & 0 & 0 & 0 & 0 & 0 \\
0 & 0 & 0 & 0 & 0 & 0 \\
0 & 0 & \sigma_d^2 & 0 & 0 & 0 \\
0 & 0 & 0 & \sigma_{\mu_\alpha^*}^2 & \varrho_{\mu_\alpha^* \mu_\delta} \sigma_{\mu_\alpha^*} \sigma_{\mu_\delta}  & 0 \\
0 & 0 & 0 & \varrho_{\mu_\alpha^* \mu_\delta} \sigma_{\mu_\alpha^*} \sigma_{\mu_\delta} & \sigma_{\mu_\delta}^2 & 0 \\
0 & 0 & 0 & 0 & 0 & \sigma_{v_{los}}^2 \\
\end{bmatrix},
\end{equation}
where $\varrho_{\mu_\alpha^* \mu_\delta}$ is the correlation coefficient between the proper motion components, as given in the \gaia\ source table. Here the uncertainties in the position $(\alpha, \delta)$ are assumed to be negligible and we are assuming that the distances are uncorrelated with the astrometric parameters.  Our assumption that the distances are uncorrelated with the proper motions cannot be strictly true, especially for nearby sources, as the distances from \cite{CBJ2021} and P25 are informed by the parallaxes, but are smaller than the correlations between the parallaxes and proper motions, since these distances are also informed by the (uncorrelated) photometry.  

The correlation matrix of the observables for each star $i$ is transformed to galactocentric cylindrical coordinates, and a star is  fully represented by three-dimensional vectors of velocity $\bm{v}_i$, velocity uncertainties 
$\bm{\sigma}_{v_i}$ and correlations $\bm{\varrho}_{v_i}$.
\begin{equation}
\bm{v}_i =
\begin{bmatrix}
v_{R,i}\\
v_{\phi,i}\\
v_{Z,i}
\end{bmatrix},
\bm{\sigma}_{v_i}  =
\begin{bmatrix}
\sigma_{v_{R,i}}\\
\sigma_{v_{\phi,i}}\\
\sigma_{v_{Z,i}}
\end{bmatrix},\rm{~and~}
\bm{\varrho}_{v_i}  =
\begin{bmatrix}
\varrho_{v_R,v_\phi,i}\\
\varrho_{v_R,v_Z,i}\\
\varrho_{v_\phi,v_Z,i}
\end{bmatrix},
\end{equation}
where $v_{R,i}, v_{\phi,i}$ and $v_{Z,i}$ are the radial, tangential and vertical components, respectively, $\sigma_{v_{R,i}}, \sigma_{v_{\phi,i}}$ and $\sigma_{v_{Z,i}}$ their associated uncertainties, and $\varrho_{v_R,v_\phi,i}, \varrho_{v_R,v_Z,i}$ and $\varrho_{v_\phi,v_Z,i}$ the correlation coefficients between the observed velocities. The corresponding observational covariance matrix is thus:
\begin{equation}
    \boldsymbol{\Sigma}_{\text{obs},i} = \begin{bmatrix}
    \sigma_{v_{R,i}}^2 & \varrho_{v_R,v_\phi,i}\sigma_{v_{R,i}} \sigma_{v_{\phi,i}} & \varrho_{v_R,v_Z,i}\sigma_{v_{R,i}} \sigma_{v_{Z,i}} \\
    \varrho_{v_R,v_\phi,i}\sigma_{v_{R,i}} \sigma_{v_{\phi,i}} & \sigma_{v_{\phi,i}}^2 & \varrho_{v_\phi,v_Z,i}\sigma_{v_{\phi,i}} \sigma_{v_{Z,i}}\\
    \varrho_{v_R,v_Z,i}\sigma_{v_{R,i}} \sigma_{v_{Z,i}} & \varrho_{v_\phi,v_Z,i}\sigma_{v_{\phi,i}} \sigma_{v_{Z,i}} & \sigma_{v_{Z,i}}^2
    \end{bmatrix}
    \label{eq:sigmaobsi}
\end{equation}
This observational covariance matrix is derived from Eq. (\ref{eq:cov}) using a Jacobian approach to propagating the errors and correlations, as detailed in GC23. 

\subsection{Kinematic Modelling}
\label{sec_model}
Each  cell is represented by a 9-parameter velocity ellipsoid  
\begin{equation} 
\bm{\theta} = \left(V_R,V_\phi,V_Z, \sigma_R,\sigma_\phi,\sigma_Z, \rho_{R\phi},\rho_{RZ},\rho_{\phi Z} \right)
\end{equation}
that we  fit to the observed distributions of velocities $\bm{v}_i$ in the cell, taking into account their uncertainties $\bm{\sigma}_{v_i}$ and correlations $\bm{\varrho}_{v_i}$.  
The  radial, azimuthal, and vertical velocity components in the cell are defined by the model velocity vector
\begin{equation}
\bm{V} =
\begin{bmatrix}
 V_R\\ V_\phi\\ V_Z 
 \end{bmatrix},
\end{equation} 
and  $\sigma_R,\sigma_\phi,\sigma_Z$ are the cell velocity dispersions while $\rho_{R \phi},\rho_{R Z},\rho_{\phi Z}$ are the  correlation coefficients between the axes of the velocity ellipsoid.  This model differs from GC23 because the observed velocity correlations $\bm{\varrho}_{v_i}$ are now taken into account, as well as the kinematic correlations of the velocity ellipsoid through $\rho_{R \phi}, \rho_{R Z}$ and $\rho_{\phi Z}$.  These parameters are essential to constrain the tilt angles of the velocity ellipsoid,   and particularly the vertex deviation for the $(R,\phi)$ coordinates.

The model thus assumes that the observations are independent and follow a multivariate Gaussian distribution. The probability density for an observation $i$ is
\begin{equation}
\mathcal{N}\!\left(\bm{v}_i\mid\bm{V},\bm{\Sigma}_i\right)
=
(2\pi)^{-3/2}
\left|\bm{\Sigma}_i\right|^{-1/2}
\exp\!\left(
-\frac{1}{2}
(\bm{v}_i-\bm{V})^{\mathsf T}
\bm{\Sigma}_i^{-1}
(\bm{v}_i-\bm{V})
\right).
\end{equation}

The total covariance matrix $\bm{\Sigma}_i$ is the sum of the  observational covariance matrix (Eq.~\ref{eq:sigmaobsi}) and the intrinsic  covariance of the cell:
\begin{equation}
\bm{\Sigma}_i = \bm{\Sigma}_{\mathrm{obs},i}  + \bm{\Sigma}_{\mathrm{intrinsic}}
\end{equation}
where the intrinsinc covariance matrix is given by
\begin{equation}
\bm{\Sigma}_{\mathrm{intrinsic}}
=
\begin{bmatrix}
\sigma^2_R
&
\rho_{R \phi}\sigma_R\sigma_\phi
&
\rho_{R Z}\sigma_R\sigma_Z
\\[5pt]
\rho_{R \phi}\sigma_R\sigma_\phi
&
\sigma^2_\phi
&
\rho_{\phi Z}\sigma_\phi\sigma_Z
\\[5pt]
\rho_{R Z}\sigma_R\sigma_Z
&
\rho_{\phi Z}\sigma_\phi\sigma_Z
&
\sigma^2_Z
\end{bmatrix} .
\end{equation}

Assuming conditional independence of the  observations in the cell, the total likelihood is the product of the individual multivariate Gaussian densities:
\begin{equation}
\mathcal{L}(\bm{\theta})
=
\prod_{i=1}^{N_c}
\mathcal{N}\!\left(\bm{v}_i\mid\bm{V},\bm{\Sigma}_i\right),
\end{equation}
$N_{c}$ being the total number of stars in the cell.
 
In practice, we perform a Bayesian inference where an Markov Chain Monte Carlo (MCMC) sampler explores the posterior distribution to estimate the parameters and their covariances and we use the natural log-likelihood, which is typically more numerically stable to evaluate. The MCMC sampler used is \texttt{emcee} \citep{2013Foreman}. From Bayes' theorem $p(\bm{\theta}\mid \{\bm{v}_i\}_{i=1}^{N_c}) \propto \mathcal{L}(\bm{\theta})\,p(\bm{\theta})$, where $p(\bm{\theta})$ is the prior distribution, the log-posterior probability  is then
\begin{equation}
\ln p(\bm{\theta}\mid \{\bm{v}_i\}_{i=1}^{N_c})=\ln\mathcal{L}(\bm{\theta})+\ln p(\bm{\theta})
\end{equation}
with
\begin{equation}
\ln\mathcal{L}(\bm{\theta})
=
-\frac{1}{2}\sum_{i=1}^{N}
\left(
3\ln(2\pi)
+\ln\left|\bm{\Sigma}_i\right|
+(\bm{v}_i-\bm{V})^{\mathsf T}
\bm{\Sigma}_i^{-1}
(\bm{v}_i-\bm{V})
\right).
\end{equation} 

\begin{figure}
\includegraphics[width=1.\columnwidth]{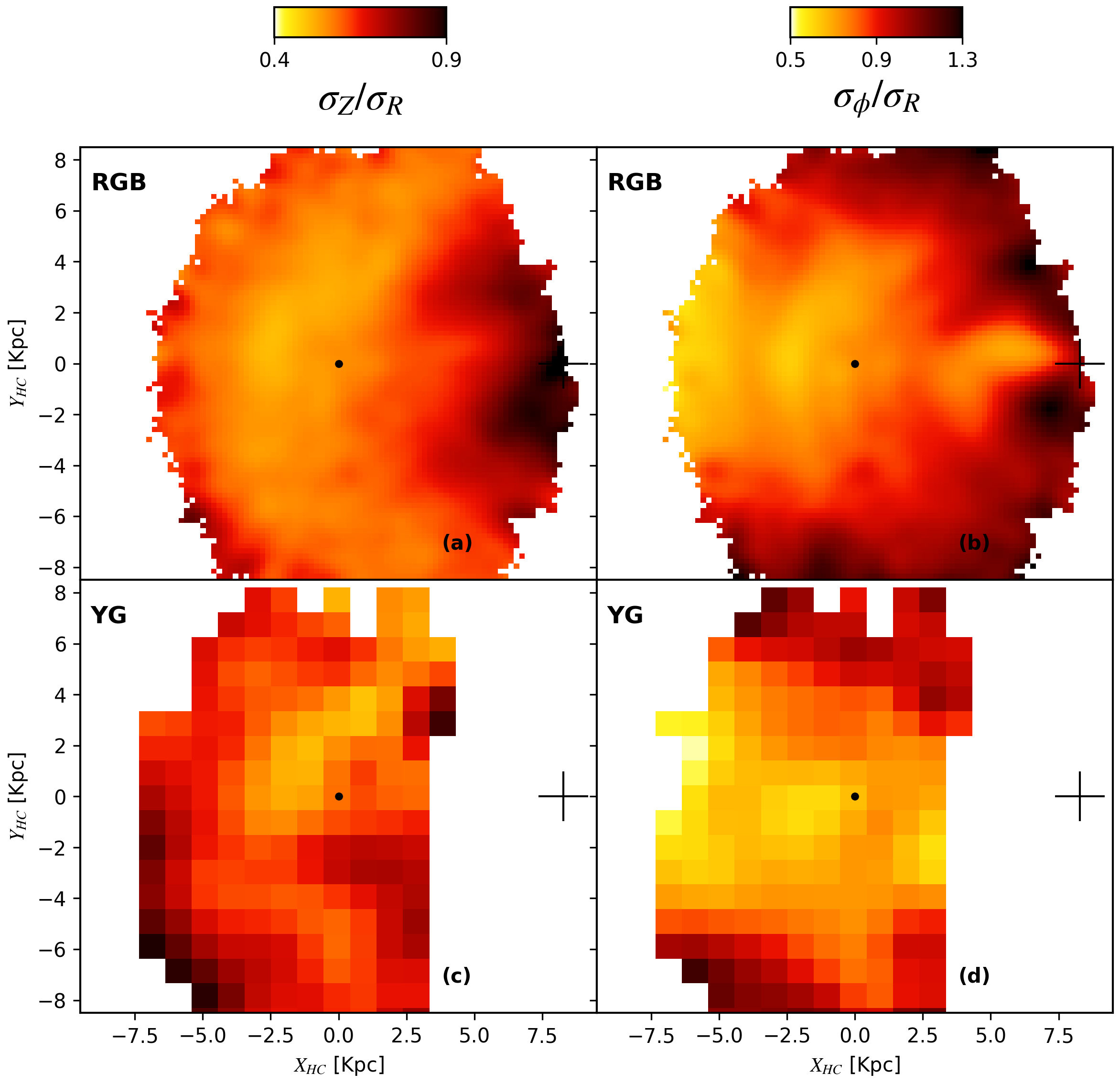} 
\caption{Maps of the velocity dispersion ratios (\sigratvert{} and \sigratrad) for the RGB sample (top row) and the YG sample (bottom row).  } \label{fig:dispers_rat}
\end{figure}
\begin{figure*}
\includegraphics[width=2.\columnwidth]{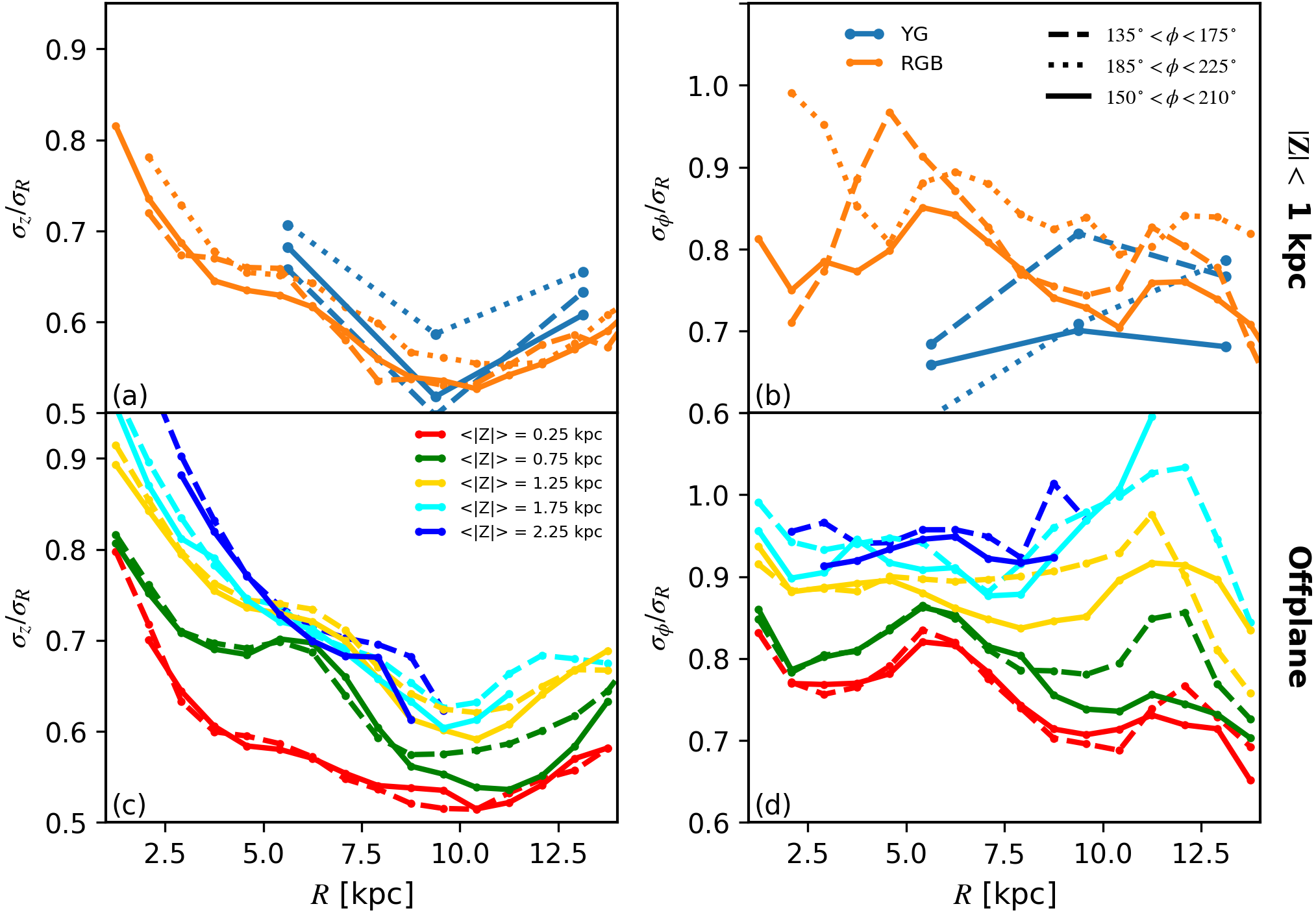}
\caption{Top panels (a,b) show the velocity dispersion ratios as a function of radius $R$ for the YG (blue) and the RGB (orange) populations. The profiles are shown for two azimuthal ranges symmetric about $\phi$=180$^{\circ}$(dashed/dotted curves) and additionally for the range $150^\circ < \phi < 210^\circ$ (solid curve). Bottom panels (c,d) show the velocity dispersions (only for the RGB) both as a function of $R$ and $Z$ for slices at $Z>0$ (solid curves) and $Z<0$ (dashed curves) respectively.} \label{fig:dispers_R}
\end{figure*}
For the priors $p(\bm{\theta})$,  we explored the following uniform distributions for every cell: 
\begin{equation}
 \begin{aligned}
-100 < V_R < 100 \kms\\
-100 < V_\phi < 300 \kms\\
-70 < V_z < 70 \kms \\
0 < \sigma_R,\sigma_\phi,\sigma_Z < 180 \kms \\
-1 < \rho_{R \phi}, \rho_{R Z}, \rho_{\phi Z} < 1. 
 \end{aligned}
\end{equation}

These priors are based on the velocity maps published in GC23.
Our Markov chain was made of 32 random walkers which started at different initial values, randomly drawn near the median of  $\bm{v}_i$ in the cell for the velocities,  1.5 times the median absolute deviations of $\bm{v}_i$  for the velocity dispersions, and $0$ for the three correlation coefficients. 
Among the 2000 steps that we imposed on the walkers,  the initial 200 steps from the chain were used as burn-in to reach a stationary state. 
The adopted parameters are then the 50th percentiles of the samples in the marginalized posterior distributions, and the differences between the 50th percentiles and the 16th and 84th percentiles define the lower and upper parameter uncertainties, respectively. 
In case the walkers did not allow convergence, the cell was discarded from the maps. 

\section{Kinematic maps}
\label{sec:kinmaps}
The maps of the mean galactocentric velocities (\vrgc,\vphi,\vzgc) and the velocity dispersions $(\sigma_R, \sigma_\phi, \sigma_Z)$ are  very similar to those already found in GC23, and are presented in Figure~\ref{fig:sigvel_maps_app}. Unless otherwise stated we present the RGB kinematic maps smoothed over 0.4 kpc (2 times the cell size).

As previously noted, the velocity maps show clear radial and azimuthal variations due to the asymmetries of the disc, with the \vzgc\ showing positive velocities in the outer disc due to the warp, and \vrgc\ showing the clear signature of the bar with strong azimuthal variations in the inner Galaxy. Meanwhile the \vphi\ map, covering a much larger range of velocities, does not show any noteworthy features, other than the tilted ellipse one would expect in the bar region.  While the new RGB velocity maps are very similar to those shown in GC23, the maps of the YG sample cover a much larger range than the Upper Main Sequence sample in GC23, now covering a comparable extent of the Galactic disc as the RGB sample, albeit not reaching the inner parts of the Galaxy.  The \vzgc\ map for the YG sample is quite similar to that of the RGB sample, with the maximum of vertical velocities displaced toward positive galactic azimuths. The \vphi\ and \vrgc\ maps of the YG sample show less variation than RGB maps, mostly as a consequence of not reaching the bar region in the inner Galaxy. 

As noted above, due to large variation of the \vphi\ over radius, variations on the order of $\sim 10$\kms are not easily seen. We therefore derive an average $V_\phi(R)$ radial profile using the \vphi\ of the cells over the restricted azimuthal range of $150^\circ<\phi<210^\circ$ (upper panel in Fig.~\ref{fig:vphi_prof}) and subtract this from the observed \vphi\ to arrive at a $\Delta V_\phi$ map, shown in Fig.~\ref{fig:vphi_prof} for the RGB and YG samples. In the central regions of the Galaxy, the $\Delta V_\phi$ map of the RGB sample exhibits a clear signature of the bar (larger and smaller towards the bar minor and major axes, respectively), while in the outer disk ($R>5$ kpc), some substructures are present in both samples, which may or may not be associated with the spiral structure of the Milky Way. Indeed, spiral arms can generate features in $\Delta V_\phi$, depending on their dynamical nature \citep{Binney2008, Monari:2016, Grand:2016}. However, more precise data are presumably needed to obtain a clearer signal in this space.

The velocity dispersions and their ratios (\sigratrad, \sigratvert) in the Galactic disc encode information such as disc heating, stellar diffusion and general fluctuations to the gravitational field that could be a result of non-axisymmetric features (spiral arms/bar). 
The random motions show a large variation with radius (see bottom panel of Fig.~\ref{fig:sigvel_maps_app}, and upper row of Fig.~\ref{fig:vphi_prof} for the radial profiles), which makes it difficult to identify possible asymmetries by eye. We thus measured residual velocity dispersion maps $\Delta\sigma_R$ and $\Delta\sigma_\phi$  by subtracting the radial profiles of $\sigma_R$ and $\sigma_\phi$ from the corresponding maps. These residuals are shown in the four bottom right panels of Fig.~\ref{fig:vphi_prof}. At $R < 5$ kpc, both $\Delta\sigma$  maps show strong  residuals associated with the bar. Residuals of $\sigma_R$ seem to cancel out along the bar major axis, and are larger perpendicularly to the bar. Along the bar major (minor, respectively) axis, $\sigma_\phi$ is lower (larger) than the mean profile. Tangential random motions are thus larger perpendicularly than along the bar. This picture agrees with the pattern seen in $\Delta V_\phi$, as they both trace significant gradients of tangential velocity as a function of $\phi$. The area of positive $\Delta V_\phi$ and $\Delta \sigma_\phi$ is much larger than that of negative residuals. This is because at a given radius tangential motions are lower when stars are closer to, and inside, the bar. Since a wedge of main direction near the bar major axis was used to infer the radial profiles, the mean velocity and dispersion are therefore artificially low, and residuals larger beyond the wedge. Beyond $R=5$ kpc, the  residual of the radial component is  increasing towards smaller and larger $\phi$, while no clear pattern of $\Delta \sigma_\phi$ can be seen with $\phi$. It is  either lower or larger than the average in the spiral arms traced by the overdensity contours of YG stars. 

We present the face-on maps of the velocity  dispersion ratios in Fig~\ref{fig:dispers_rat}. Additionally, we show the dispersion ratio radial profiles for the two populations as a function of radius $R$ 
within $45^\circ$ of the Galactic meridian ($\phi=$180$^{\circ}$) in Fig~\ref{fig:dispers_R}, as well as 
the profiles at 135$^{\circ}<\phi<$175$^{\circ}$ (blue curves) and 185$^{\circ}<\phi<$225$^{\circ}$. The `U'-shaped profile of \sigratvert{}, with a broad minimum at about $R=R_\odot$ can be compared with the models derived by \citet[][their Fig~14]{Sharma21_veldisp}. Similar to $\Delta V_\phi$, outside the corotation radius, both samples 
show mostly a smooth radial variation for \sigratvert, while both samples show a steep rise of the ratio \sigratrad\ for $|\Delta \phi'| > 45^\circ$ .  

Following \citet{Anguiano2018}, we find the anisotropy parameter 
\begin{equation}
    \beta = 1 - \frac{\sigma^2_\phi + \sigma^2_Z}{2\sigma^2_R},
\end{equation} where $\beta \sim 0$ is for an isotropic velocity ellipsoid and $\beta > 0$  corresponds to a velocity ellipsoid that is radially biased  \citep{Binney2008}. As $\sigma_\phi > \sigma_Z$, $\beta < 0$ corresponds to a tangentially biased ellipsoid while $\beta <<0$ corresponds to more circular orbits.
We map $\beta$ in Fig~\ref{fig:aniso_face_on_rgb_yg} for the RGB and YG samples. We find $\beta > 0$ throughout the disc, except at low radius where the RGB sample indicates that $\beta < 0$ for $\phi < 130^\circ$ and $\phi > 230^\circ$, near the bar minor axis. 
We measure an anisotropy parameter $\beta = 0.57$ in the cell of the Sun position, and a median $\beta = 0.62$ within $150^\circ < \phi < 210^\circ$. The velocity ellipsoid is thus clearly more radial in the outer disc. The larger anisotropy parameter is at $R \sim 10.4$ kpc, roughly within $|Y_{HC}| < 0.6$ kpc, thus in an interarm region delineated by contours of overdensity of the YG stars. Interestingly, the radial variation of $\beta$ is consistent with that seen in nearby galactic disks, where the radial bias of the stellar orbits, as measured by integral field spectroscopy, becomes stronger with increasing radius \citep{2018chemin}. 

\section{Velocity ellipsoid: Vertex deviation and Tilt}
\label{sec:vertdev}

\begin{figure}
\includegraphics[width=1.\columnwidth]{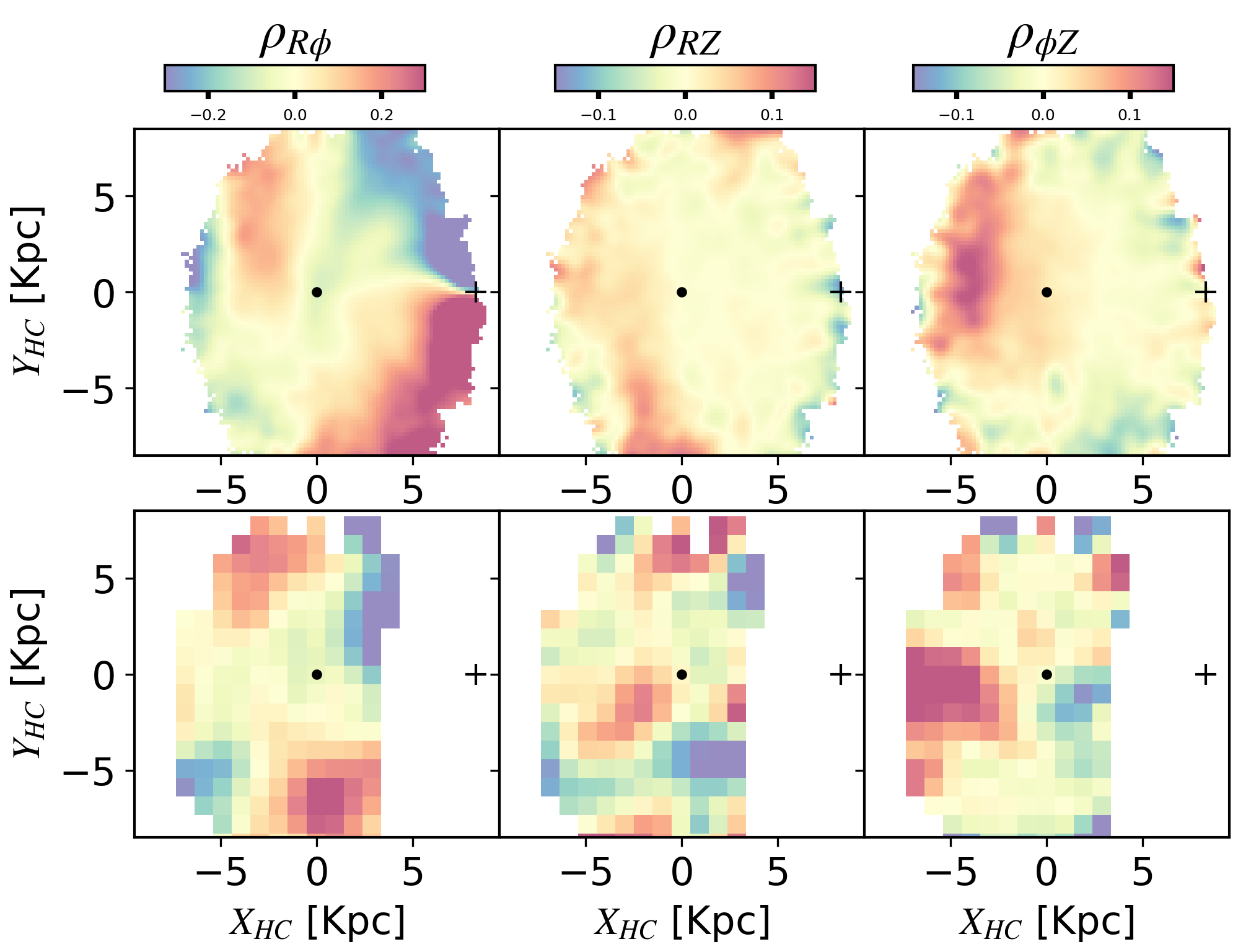} 
\caption{Maps of the correlation coefficients between velocities of the RGB and YG stars, top and bottom rows respectively. From left to right, correlations between the radial and azimuthal components (\rhort), the radial and vertical components (\rhorz), and the azimuthal and vertical components (\rhotz) are shown.} \label{fig:corrmaps}
\end{figure}

In addition to the mean velocities and velocity dispersions, our model includes the velocity correlations that describe the orientation of the (local) velocity ellipsoid for each cell.  
In Fig.~\ref{fig:corrmaps} we show maps of the derived velocity correlation coefficients (\rhort, \rhorz, \rhotz) for both the \rgb{} and the \yg{} samples.

Notwithstanding the spatial sampling differences, the large scale trends are preserved in both the populations in the \rhort\ (panels a,d) maps. This includes, in particular, the large red feature present in the second quadrant ($0<Y$ \& $-5<$\xgc$<0$). Similarly, in the 
\rhotz\ (panels c,f) both maps show a high positive correlation in the outer disc (\xgc$<0$), although there are differences in the azimuthal direction of the peak of the correlations.  By taking into account the correlation coefficients between the uncertainties of the proper motion components, and how these correlations propagate into the uncertainties of our derived galactocentric velocity components, we are now able to estimate the intrinsic velocity correlations that describe the orientation of the local velocity ellipsoid.

\begin{figure*}
\includegraphics[width=2.\columnwidth]{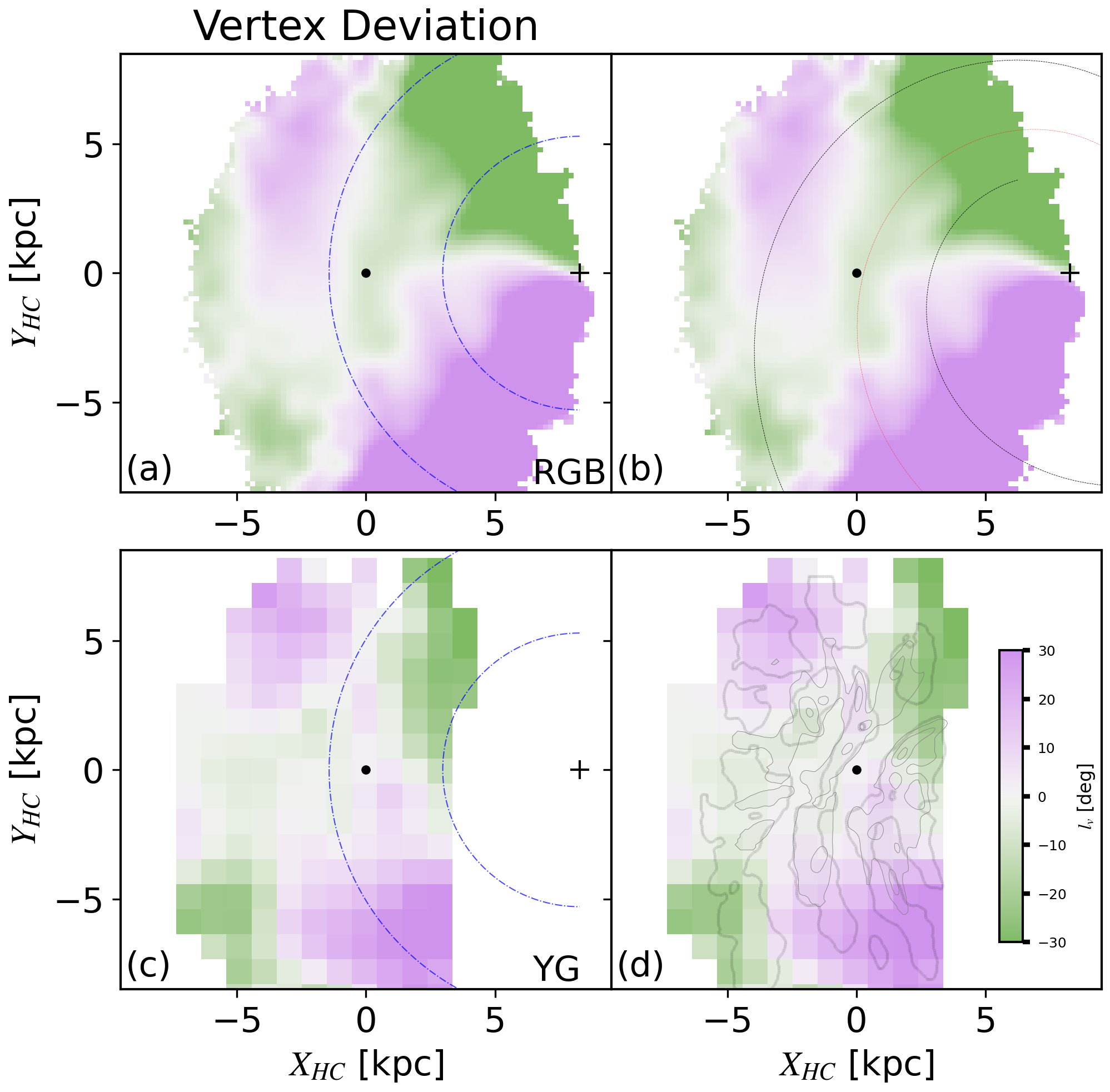}
\caption
{Maps of the vertex deviation for the RGB (top) and YG (bottom) samples. In panels (a,c) the bar's Corotation Radius (CR) and the OLR are shown as dashed blue lines. For the RGB map in Panel (b), the location of the spiral arms inferred from the NIR from \citet{Drimmel2000} (solid black curves) and the interarm location (solid red curve) are shown. While for the YG map in panel (d) the spiral arm contours for young stars (YG/UMS) from \citet{Poggio:2025} are overlaid. The locations of the Sun (black dot) and the Galactic center (black cross) are indicated on both.} \label{fig:lvface_on_rgb_yg}
\end{figure*}
\emph{Vertex deviation: } In particular, we can map the angle between the major axis of the velocity ellipsoid and the radial vector at the Galactic midplane, known as the vertex deviation angle $l_v$ that is classically defined as:
\begin{equation}
l_{\mathrm{v}} = \frac{1}{2} \arctan \left( \frac{2\,\rho_{R,\phi}\, \sigma_{R}\, \sigma_{\phi}}{\sigma_{R}^{2} - \sigma_{\phi}^{2}} \right) 
\end{equation} but this is valid only under the epicyclic approximation ($\sigma_{R}^2 > \sigma_{\phi}^2$), so we modify the definition following \citet{Vorobyov:2008} and \citet{Roca-Fabrega:2014} as, 
\begin{align}
\tilde{l}_{\mathrm{v}} = \begin{cases} 
l_{\mathrm{v}} & \text{if } \sigma_{R}^2 > \sigma_{\phi}^2 \\ 
l_{\mathrm{v}} + \text{sign}\left(\rho_{R,\phi}   \right) \frac{\pi}{2} & \text{if } \sigma_{R}^2 < \sigma_{\phi}^2.
\end{cases}
\end{align} Figure \ref{fig:lvface_on_rgb_yg} shows the face-on (\xgc,\ygc) maps of the vertex deviation \lv{} for the two populations. While in the older RGB sample the vertex deviation spans $-60^{\circ}<\,$\lv{}$\,<60 ^{\circ}$ in the younger sample $-30^{\circ}<\,$\lv{}$\,<30 ^{\circ}$ is typically half as large. On each map we overlay spiral arm models that are appropriate to the population, using the NIR model from \cite{Drimmel2000} for the RGB, while for the YG we use the contours from \cite{Poggio:2026}.  Not surprisingly, these maps are quite similar to the $\rho_{R\phi}$ velocity correlation maps (left panels of Fig. \ref{fig:corrmaps}).

\begin{figure}
    \includegraphics[width=1\columnwidth]{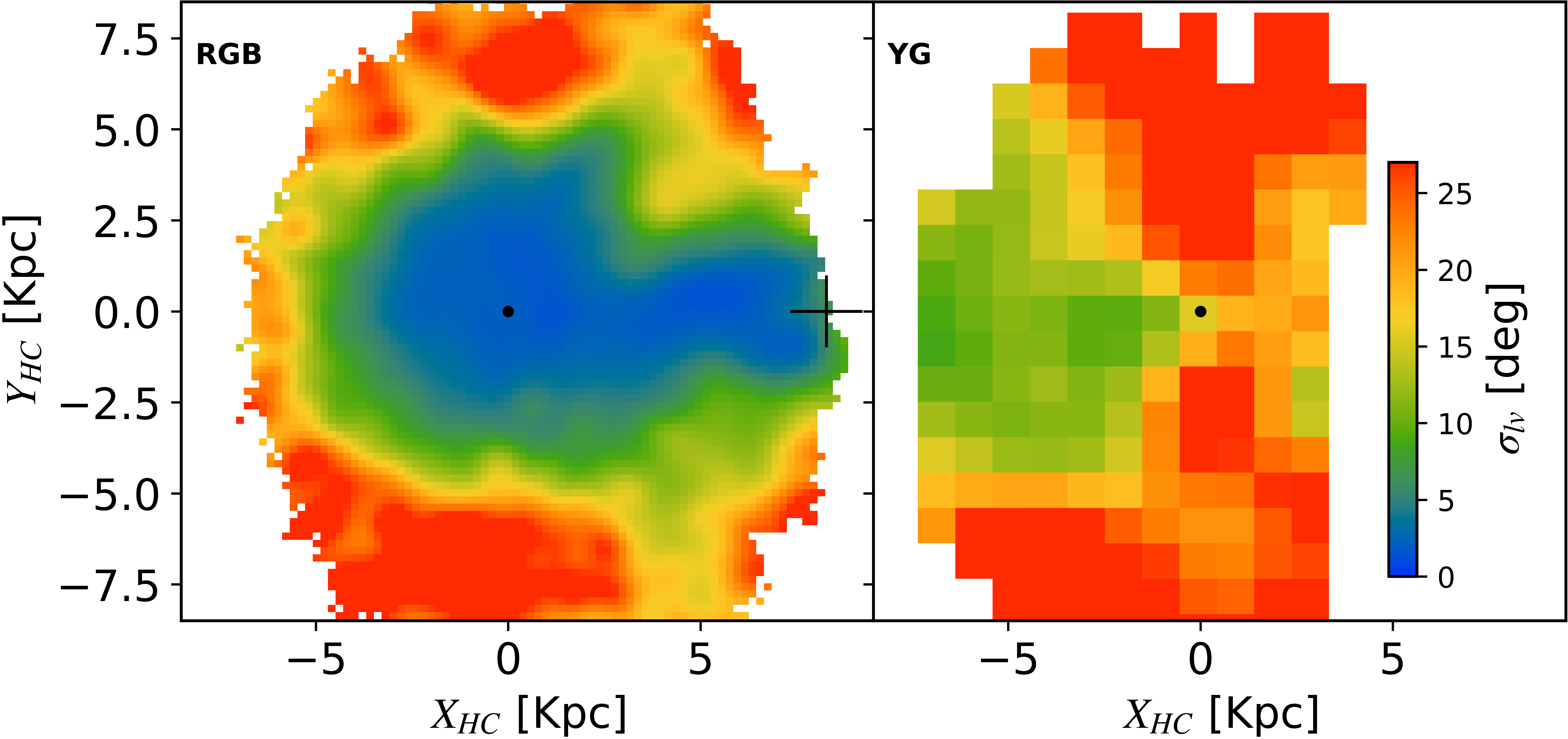}  
\caption{Map of the uncertainty in the vertex deviation for the YG (left) and for the RGB (right), with the latter map smoothed over 0.5 kpc.} \label{fig:vdeverr_faceon}
\end{figure}

\begin{figure}
    \includegraphics[width=1\columnwidth]{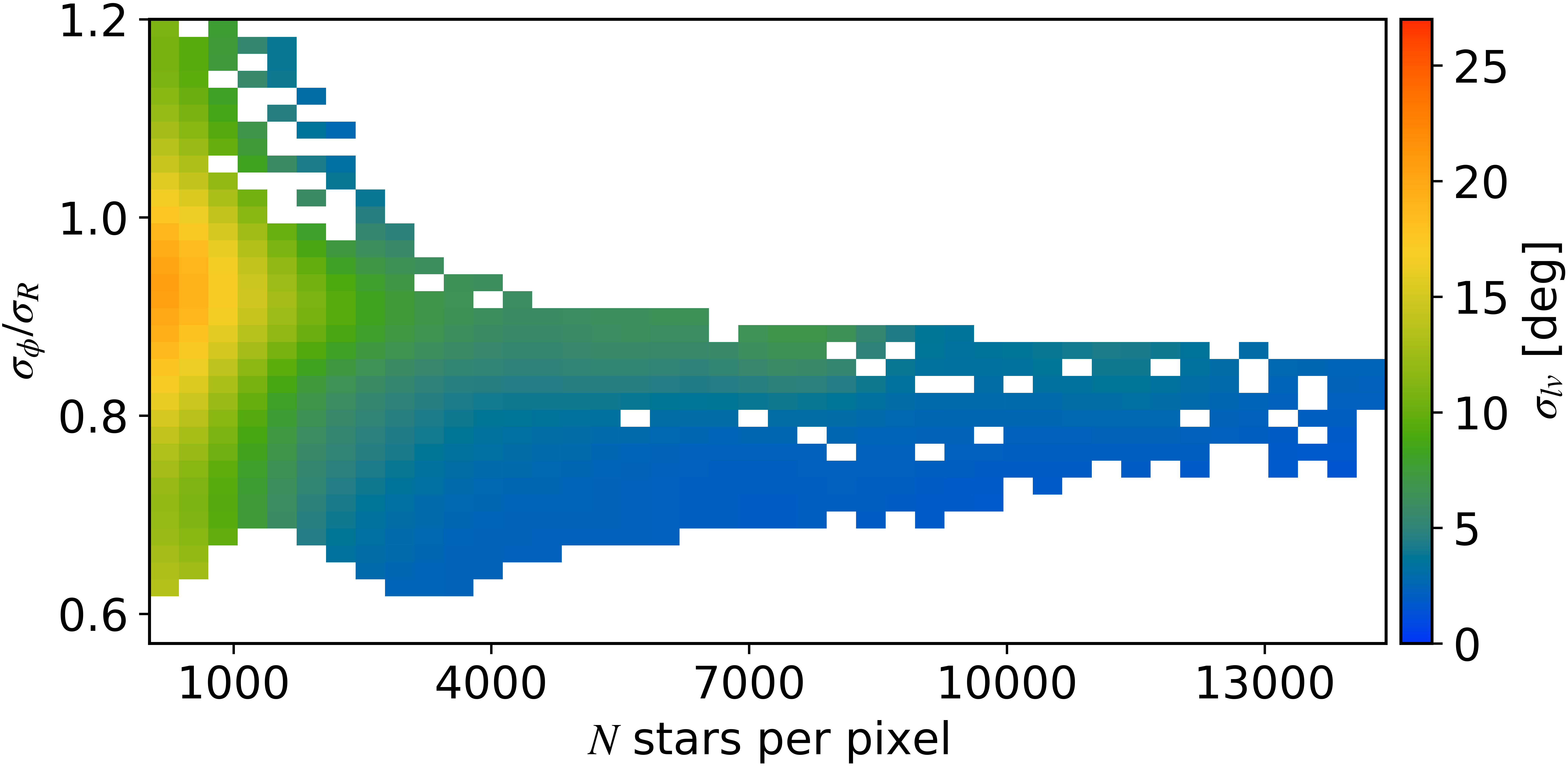}  
\caption{The uncertainty in the vertex deviation for the RGB sample as a function of the sphericity of the velocity ellipsoid, \sigratrad{}, and the number of stars per pixel. The most uncertain region is around \sigratrad{} $\sim1$ and for stellar density lower than 1000 stars per pixel.} \label{fig:uncvertdev}
\end{figure}
\begin{figure*}
\includegraphics[width=2.\columnwidth]{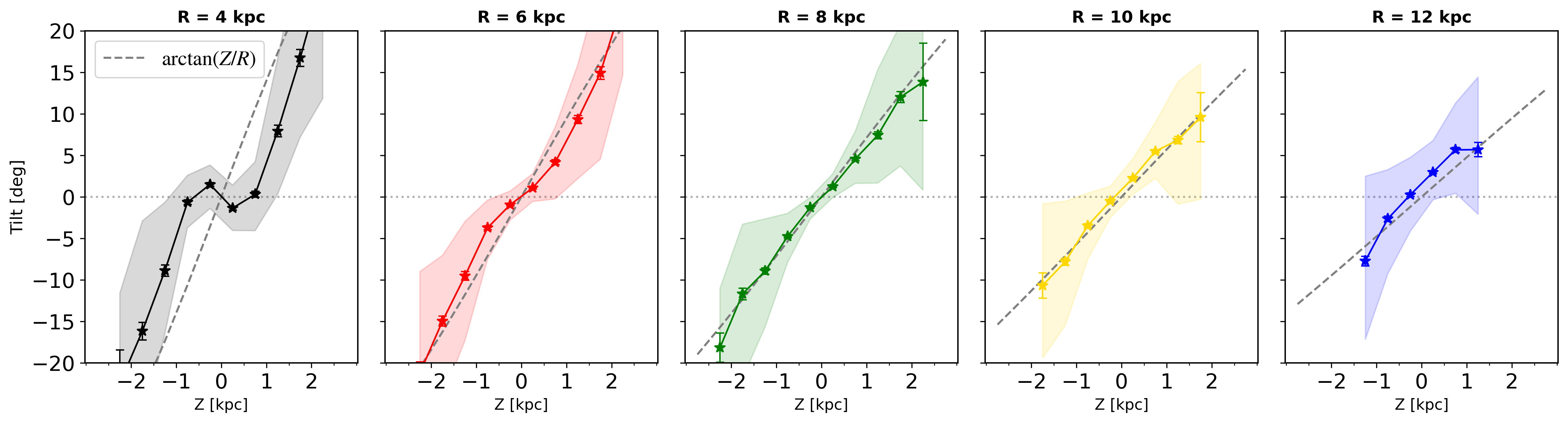} 
\caption{Tilt of the velocity ellipsoid for the RGB sample as a function of Z and in 2 kpc wide non-overlapping annuli of galactocentric radius \rgal{}. The dashed gray curve corresponds to a perfectly spherical ellipsoid where $\gamma_{0}=1$.} \label{fig:verttilt}
\end{figure*}

The expression for the uncertainty in the vertex deviation, $\epsilon_{l_v}$, is derived using standard error propagation (see \autoref{sec:vertdev_unc}) and shown in Fig.\ref{fig:vdeverr_faceon} for the RGB and YG samples. 
The uncertainty is most sensitive to the number density in a given pixel and the sphericity of the velocity ellipsoid, \sigratrad{}, as shown in Fig.~\ref{fig:uncvertdev} for the RGB sample.  We find that \lv{} is highly uncertain in bins with the lowest number density and where \sigratrad{}$\sim$1 i.e., where the velocity ellipsoid is nearly spherical and thus has no preferred vector. For example, with a \sigratrad$=0.9$, $N$ must be greater than $\sim 1000$ to reach an uncertainty of $\epsilon_{l_v} < 15^\circ$, while $N\sim300$ is sufficient when \sigratrad$=0.8$.  As seen in Fig.~\ref{fig:vdeverr_faceon}, this level of uncertainty can be reached for the RGB sample within about 5\kpc of the Sun, except in the direction of the Galactic bulge, where the large number of stars permits us to map the vertex deviation almost as far as the Galactic center.  

Meanwhile, the uncertainty for the YG sample shows a similar dependency on \sigratrad{} at small $N_s$, showing an uncertainty of $\epsilon_{l_v} > 15^\circ$ for \sigratrad{}$> 0.7$.
For the YG sample, which contains three orders of magnitude fewer stars than the RGB sample, estimating \lv\ is more challenging.  Fortunately this sample shows a \sigratrad$<0.7$ over a restricted galactic longitude range of $130^\circ < l < 230^\circ$.

\emph{Tilt:} To investigate the tilt of the local velocity ellipsoid (\gamtilt{}) with respect to $Z$, we compute the kinematic maps in vertical slices where each slice has a thickness of $\Delta Z = 0.5$\kpc while the binning in XY is unchanged from before. This was only possible for the RGB sample as the YG sample does not have a sufficient number of stars. We then evaluated the vertical tilt of the velocity ellipsoid for each XY cell,
\begin{equation}
\gamma_{\mathrm{t}} = \frac{1}{2} \arctan \left( \frac{2\,\rho_{R,Z}\, \sigma_{R}\, \sigma_{Z}}{\sigma_{R}^{2} - \sigma_{Z}^{2}} \right) 
\end{equation} For a stellar population the tilt is commonly also parameterised as,
\begin{equation}
\gamma_{\mathrm{t}} = \gamma_{0} \arctan(Z/R)
\end{equation} where the coefficient $\gamma_{0}=1$ corresponds to an ellipsoid perfectly aligned toward the Galactic center , as expected for a spherical potential, while $\gamma_{0} < 1$ indicates the ellipsoid is tilted toward a cylindrical (flatter) alignment.
Using the cells within an azimuthal range of $|\phi'|<30^\circ$, we determine the median \gamtilt{} within galactocentric radial bins of width $\Delta R = 2$\kpc for each $Z$-slice. Figure \ref{fig:verttilt} shows the variation of the vertical tilt with respect $Z$ for five radial bins between $3 < R < 12\text{ kpc}$, against the tilt expected for a spherical potential ($\gamma_{0}=1$), where the velocity ellipsoid is expected to point toward the Galactic center. We show the standard error in the median (SEM) as well as the $16^{th}$ and $84^{th}$ percentiles of the  distribution of \gamtilt{} in each radial bin. At $Z=0$ we find that the angle $\gamtilt{}=0$ at all radii, as expected. In the inner disc ($R<6$\kpc) we find that the tilt is "flat", in the sense that the velocity ellipsoid initially remains parallel with the $Z$ plane as one moves away from $Z=0$, then gradually starts to increase/decrease as one continues to move above/below the plane. However, already at the Solar circle, the velocity ellipsoid consistently points toward the Galactic center as one moves away from the Galactic plane, suggesting that already at this radius the Galactic potential is dominated by the spherical (or near spherical) halo. 

\begin{figure}
\includegraphics[width=1.\columnwidth]{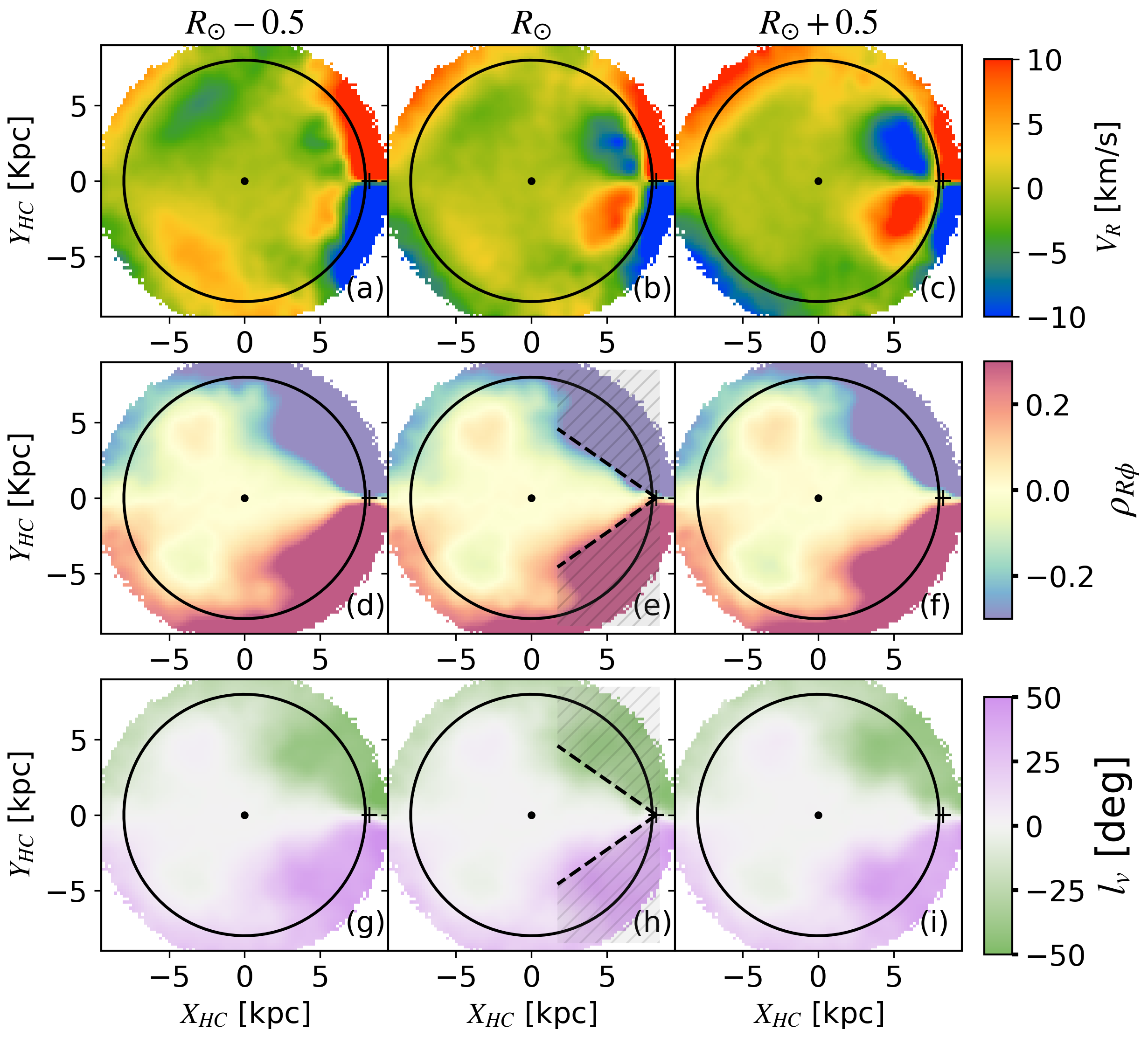} 
\caption{Impact of observational uncertainties and systematic biases using a mock catalog (Section~\ref{sec:syserrors}). Rows correspond to mean \vrgc{}, correlation coefficient (\rhort{}), and vertex deviation (\lv{}) respectively. Columns correspond to adopted Galactocentric Solar distances (\Rsun{} -0.5 kpc , \Rsun{}, \Rsun{} +0.5 kpc). The black circle indicates a heliocentric radius of 8 kpc, while the shaded patches in panels (e,h) show zones of low confidence due to high systematic uncertainties.} \label{fig:mockmaps}
\end{figure}
\begin{figure}
\includegraphics[width=1.\columnwidth]{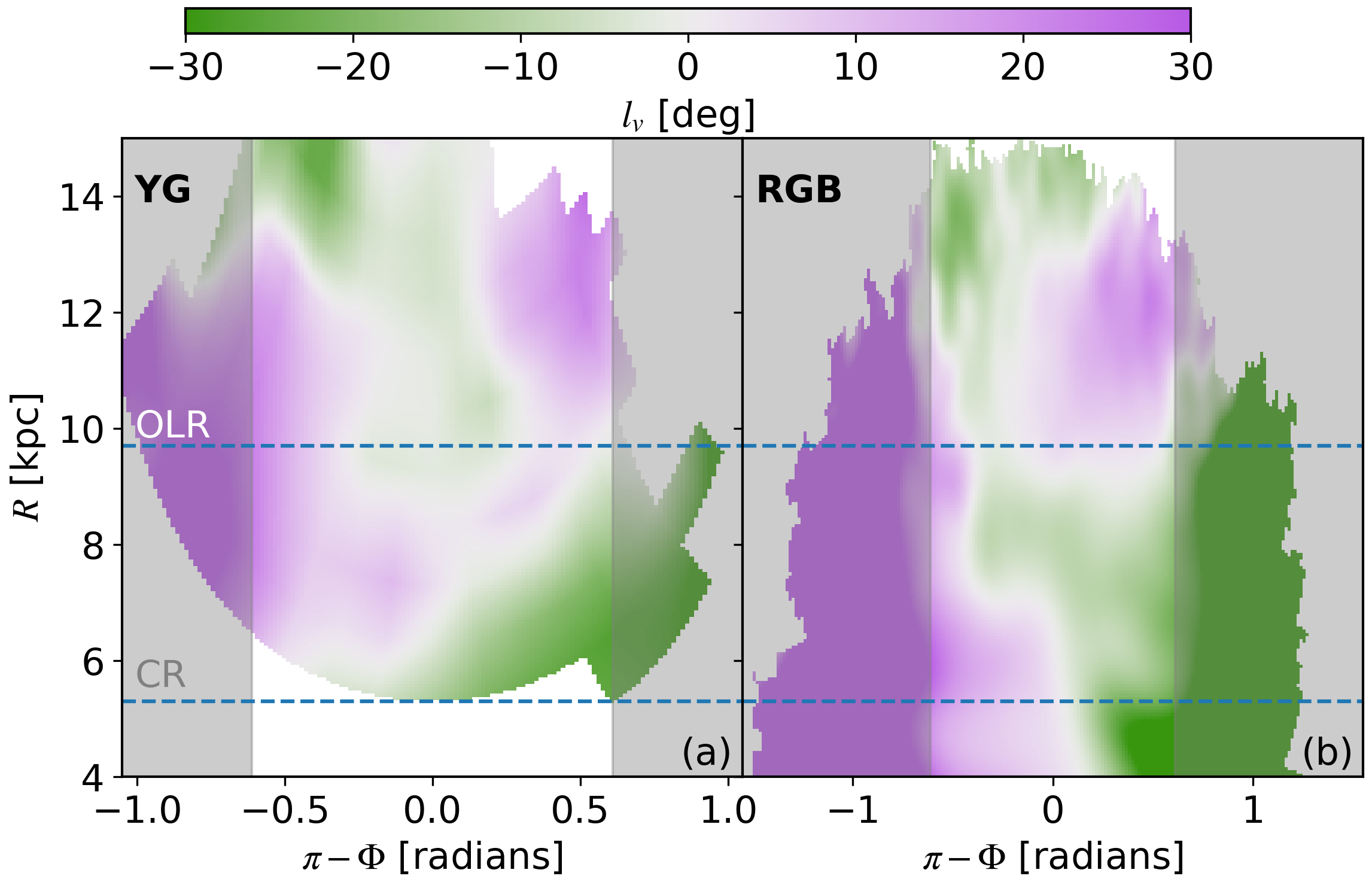} 
\caption{Vertex deviation in polar coordinates map for the YG (left) and the RGB (right) populations. The locations of the Corotation (CR) and Outer Lindblad Resonance (OLR) of the Galactic Bar are indicated by the horizontal blue dashed lines at R=5.3 kpc and R=9.7 kpc respectively. The shaded gray region corresponds to zones of low confidence due to high systematic uncertainties seen in \autoref{fig:mockmaps}.} \label{fig:vdev_polar}
\end{figure}
\section{Discussion}
\label{sec:discussion}

\subsection{Effect of systematic errors}\label{sec:syserrors}

In order to properly interpret features seen in the vertex deviation maps, we now investigate the impact of observational uncertainties on parallaxes, proper motions and line-of-sight velocities, as well as the systematic errors introduced by our assumptions when we transform our observables to the Galactocentric frame. In particular, our choice of the distance to the Galactic center (\Rsun), which also has an impact on our derived Galactocentric Solar velocity, is an obvious possible source of systematic error. 
To this end, we generate a mock catalog assuming, for simplicity, a flat ($Z=0$) uniform stellar density in the XY-plane within a heliocentric radius of $8~\mathrm{kpc}$. We generate $\sim 4$ million mock stars and adopt a nominal distance to the Galactic center \Rsun{}=8.277\kpc, as assumed in our data analysis. 

For the disc kinematics, we adopt a simple model, with no mean radial and vertical motions ($\overline{V}_R$=0 km/s, $\overline{V}_Z$=0 km/s), and mean azimuthal velocities $\overline{V}_{\phi}=\overline{V}_{\phi}(R)$ that follow the rotation curve from the RGB sample in \cite{Drimmel23_gaia}. The adopted kinematic model is intentionally simple to facilitate the identification of features introduced by observational uncertainties and systematics. The Galactocentric velocity components are then sampled from normal distributions:
\begin{equation}
V_R \sim \mathcal{N}(0, \sigma_R^2), \quad V_\phi \sim \mathcal{N}(\overline{V}_{\phi}, \sigma_\phi^2), \quad \text{and} \quad V_Z \sim \mathcal{N}(0, \sigma_Z^2),
\end{equation}
where the intrinsic velocity dispersion profiles $\sigma_R=\sigma_R(R)$, $\sigma_{\phi}=\sigma_{\phi}(R)$, $\sigma_{Z}=\sigma_{Z}(R)$ are taken from the RGB sample in \cite{Drimmel23_gaia}. However, these profiles are provided only out to R$\sim$12 kpc. For larger distances from the Galactic center, we adopt a constant velocity dispersion profile, fixed to the outer-most (largest $R$) value from \cite{Drimmel23_gaia}. Note that no velocity correlations have been introduced, so that our disk has an intrinsic zero vertex deviation, as should be the case for such a (truly) axisymmetric model. 

Once the intrinsic velocity dispersions are generated, we compute the \emph{true} observable quantities for each mock star, i.e. the true parallax, proper motion and line-of-sight velocity. We then simulate observational uncertainties by adding a random error from a zero-mean Gaussian distribution, with $\sigma_{\varpi}= 0.02$ mas for the parallax, $\sigma_{\mu_{\alpha}}= \sigma_{\mu_{\delta}}= 0.02$ mas/yr for the proper motion, and $\sigma_{v_{LOS}}= 2$ km/s. The adopted values are tailored to mimic the real data, based on the median values of the RGB observational dataset (see Section \ref{sec_data}). This simple model of the uncertainties is justified as all our real sources in our two data samples are relatively bright, since we have selected only stars from \gaia\ DR3 that have spectroscopic line-of-sight velocities. Indeed, since we assume no magnitude dependencies for our mock data, we have no need to adopt a luminosity function to generate magnitudes.  

Once the synthetic observations are generated, we convert them to Galactocentric coordinates for three different assumed values of the Galactocentric solar distance: i) for the nominal true value of \Rsun{} (i.e. assuming that we have a perfect knowledge of \Rsun{}), ii) for \Rsun{} $-$ 0.5 \kpc, and iii) for \Rsun{} +0.5 \kpc. For perspective, we note that our tests here consider the impact of \Rsun{} being over-/underestimated by 500 pc, while the estimate of \Rsun{} presented by \cite{GRAVITY2021} has a total formal uncertainty $< 40$pc. 
In any case, our assumed offsets are intentionally much larger than any realistic estimate of the uncertainty on \Rsun\ in order to clearly see the effects of assuming an incorrect value for this parameter. 
These mock samples are then analysed in the same manner as the observational dataset from which we derive the maps of correlation coefficients and the vertex deviation, with the same cell size as the RGB sample. Again note that, by design, our mock dataset has no inherent correlations between the observational uncertainties, so any resulting velocity correlations are purely a result of our introduced systematic errors, or a result of transforming uncertain quantities into a galactocentric reference frame.  

\autoref{fig:mockmaps} shows the maps of the mean galactocentric radial velocity \vrgc{} (top row), the correlation coefficient \rhort\ (middle row), and the vertex deviation \lv\ (bottom row) for the mock catalog, where for each subspace the columns correspond to the \Rsun{} $-$ 0.5 kpc, \Rsun{}, and \Rsun{} $+$ 0.5 kpc cases. For the mock catalog, under ideal conditions we would expect to see \vrgc{}$\sim$0 \kms{} in \autoref{fig:mockmaps}(b), which is only the case for heliocentric distances $\lesssim$ 5 \kpc. However, at larger distances, the injected uncertainties generate three main systematics. First, by design the mock stars were restricted to be within a \emph{true} heliocentric distance of 8 kpc (solid black circle), but distance errors will cause mock stars to be erroneously located at larger distances. That is, all stars beyond 8\kpc have systematically over-estimated distances. In those regions, significant longitude-dependent systematic patterns can be induced in \vrgc{}. Secondly, for the stars toward the inner galaxy ($X_{\rm HC}>4$ kpc) their \vrgc{} displays a dipole antisymmetric about the $Y_{\rm HC}=0$ axis, and noticeably with a significant amplitude of \vrgc{}$\sim$10 \kms{} which is about 1/5 the dipole pattern strength observed for the Galactic bar region in \gdrthree{} (Fig ~\ref{fig:sigvel_maps_app}). Finally, in the outer disc, panels (a) and (b) show that systematic patterns of positive/negative \vrgc{} at the level of a few km/s can be induced for distances $< 8 $ kpc, or even larger when distances are over-estimated ($> 8 $ kpc). No noteworthy patterns of systematic errors are seen in the other two velocity components (see Figs.~ \ref{fig:velmaps_mock} \& \ref{fig:sigmaps_mock}). 

The map of the correlation coefficient \rhort\ also exhibits a significant pattern in the inner Galaxy for azimuthal angles $|\phi'|>35^\circ$, while in the outer regions systematics at the level of $\sim$ 0.1 can be seen. Again, by construction the mock catalogue has \rhort=0, so this pattern is a systematic error in estimating \rhort. 
It should be noted that these systematic errors are independent of the assumed value of \Rsun{}, showing that they are mainly a consequence of the observational uncertainties. The other correlation coefficient maps for \rhorz\ and \rhotz\ (not shown) exhibit no significant patterns. 

The bottom row of Fig.~\ref{fig:mockmaps} shows the resulting systematic patterns induced in the estimated vertex deviation, which are mostly visible in the inner disc, similar to the derived \rhort\ maps. In the outer disc, the simulated uncertainties produce systematics of the order of 10 degrees or less within 8 kpc. Thus, in the inner disk, the estimated vertex deviation can only be considered reliable in a restricted azimuth range, inside of the dashed region in Fig.~\ref{fig:mockmaps}.

Aside from the large systematic patterns in the inner disc, the features induced by observational errors in our mock catalogs are far less prominent than the patterns observed with real data. Therefore, if our model of the observational uncertainties is realistic, we can be confident that the observed features in the real data are not due to observational artifacts. It should, however be noted, that in the mock catalog, some patterns similar to the data (though with a much lower amplitude) are reproduced. For instance, the \rhort\ maps (middle row of Fig.~\ref{fig:mockmaps}) exhibit a systematic positive (red) region in the upper left region inside the 8 kpc ring; a similar (but with a much larger amplitude) feature is also observed in the real maps. In the vertex deviation maps based on the mock catalog (bottom row of Fig.~\ref{fig:mockmaps}), a mild pattern in the outer disc can be seen, with a purple-ish region in the upper left part, and a green-ish region in the lower left part of the plot within 8 kpc. While this is much weaker compared to data, we note that the location and orientation of the pattern is somewhat similar, and clarify that some caution is needed when interpreting specific features in our observed maps.

\subsection{Vertex deviation}
\label{sec:interpretation}

\begin{figure}
\includegraphics[width=1.\columnwidth]{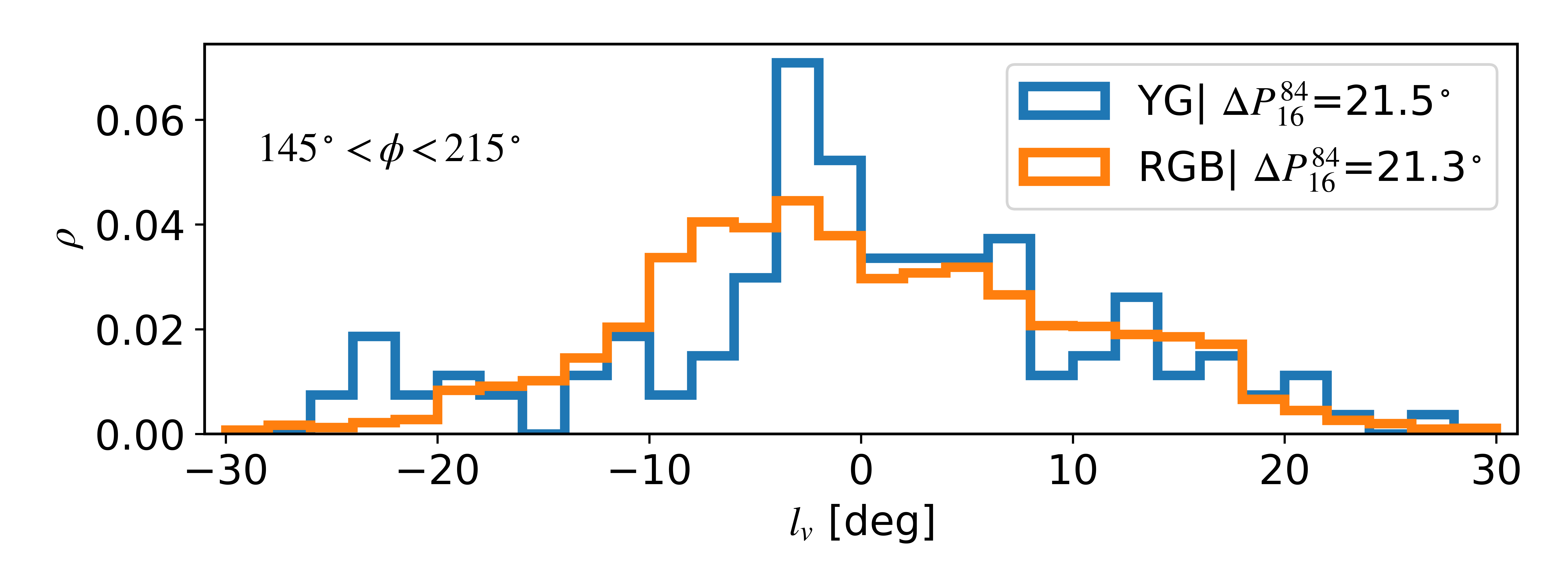} 
\caption{Density distribution of \lv{} in the high-confidence region between $145^\circ < \phi < 215^\circ$ for the YG and the RGB datasets. The $P_{84}$-$P_{16}$ percentile spread is noted in the legend and is similar for the two populations.} \label{fig:lvhist}
\end{figure}

Analytical studies predict a clear reversal in the vertex deviation, \(\lv{}\), across spiral arms in the classical density-wave picture \citep{Vorobyov:2008,Roca-Fabrega:2014}. A similar reversal is seen in strong, bar-driven spiral arms that rotate nearly rigidly, a characteristic often associated with density-wave-like structures. 
This behaviour is also compatible, however, with material-density-waves spiral arms generated by invariant-manifold orbits driven by the bar \citep{soler-terricabras26c, soler-terricabras26a, soler-terricabras26b}. 
Analytical calculations, test-particle simulations, and \(N\)-body models further show that the direction of the \(\lv{}\) reversal when crossing the spiral arm density peak depends on radius: it reverses at corotation (CR) and again at the outer Lindblad resonance (OLR) \citep[see their Fig. 2]{Roca-Fabrega:2014}. The bar can also produce azimuthal variations and sign changes in \(\lv{}\), reflecting its influence on stellar kinematics and its resonances \citep{Monari2013}. By contrast, transient or star-forming spiral arms with no well-defined pattern speed, which typically co-rotate with the disk, do not show a clear \(\lv{}\) reversal across the density peak. 

In Fig.~\ref{fig:vdev_polar} we replot the \lv{} maps for the YG and RGB populations, in galactocentric polar coordinates ($R,\pi-\phi$) such that $\pi-\phi$=0 points toward the galactic anticentre and increases in the direction of galactic rotation. We only consider the high confidence region $|\pi-\phi|<0.6$ (unshaded) to avoid the systematics seen in Fig.\ref{fig:mockmaps}. To allow a direct comparison between the populations, both panels share the same colour scale. Inside the high-confidence region, both populations span a similar overall amplitude in vertex deviation as shown by the \lv{} distributions in Fig.~\ref{fig:lvhist}, where $|\lv{}| < 30^\circ$ and the 16$^{th}$--84$^{th}$ percentile range is about 21$^\circ$ for both populations, comparable with other recent measurements \citep{Funakoshi:2024,Dmytrenko:2025}. Despite their comparable magnitudes, the spatial morphology of \lv{} in fig.~\ref{fig:vdev_polar} differs between the two populations, with one notable exception: a sign reversal from negative to positive \lv{}(green to purple) around $0.2<|\pi-\phi|<0.5$ across the bar's OLR resonance (dashed blue) at $R$=9.7 kpc. This transition is particularly sharp in the RGB (panel b), while in the YG the switch occurs slightly inside the nominal OLR,  around \rgal{}$\sim9$ kpc. More substructure is apparent outside the OLR where \lv{} alternates in sign across azimuth $|\pi-\phi|$. We note however that, unlike in the simulations of \cite{Roca-Fabrega:2014} where such sign reversals trace the spiral arm loci, establishing a similar link in our data is less straightforward. In Fig.~\ref{fig:lvface_on_rgb_yg}(b), for instance, the NIR spiral arms overlaid on the RGB map do not coincide with systematic sign flips in \lv{}. Meanwhile in the YG Fig.~\ref{fig:lvface_on_rgb_yg}(d), the Local arm (just outside the Solar circle) and the Perseus arm regions (traced by \citet{Poggio:2026}) are almost entirely dominated by positive and negative \lv{} respectively. In their study using a sample of galactic Cepheids, \cite{Funakoshi:2024} also found the same sense of \lv{} across these two arms\footnote{Their Perseus arm \citep[adopted from][]{Reid2019} corresponds to our Local arm, and their Outer arm \citep[adopted from][]{Hou:2014} corresponds to our Perseus arm.} and noted an absence of sign switching across them, linking this behaviour to a disrupting and a growing arm phase respectively hinting at a transient nature of these arms. Given that the current YG sample is dominated by high uncertainties, we refrain from over-interpreting fine-scale arm-by-arm variations. 

On larger spatial scales, however, the radial reversal in the \(\lv{}\) maps of \autoref{fig:vdev_polar} most clearly seen in the older RGB population occurs close to the OLR of the bar of the Milky Way, and may indicate a density-wave-like kinematic pattern, with the spiral arms sharing the bar’s CR and OLR, something that would be consistent with a manifold-driven origin. Details on the \(\lv{}\) maps obtained from controlled simulations of invariant manifold driven spiral arms will be presented in a future paper (Soler-Terricabras et al. in prep).

\begin{figure}
\includegraphics[width=\columnwidth]{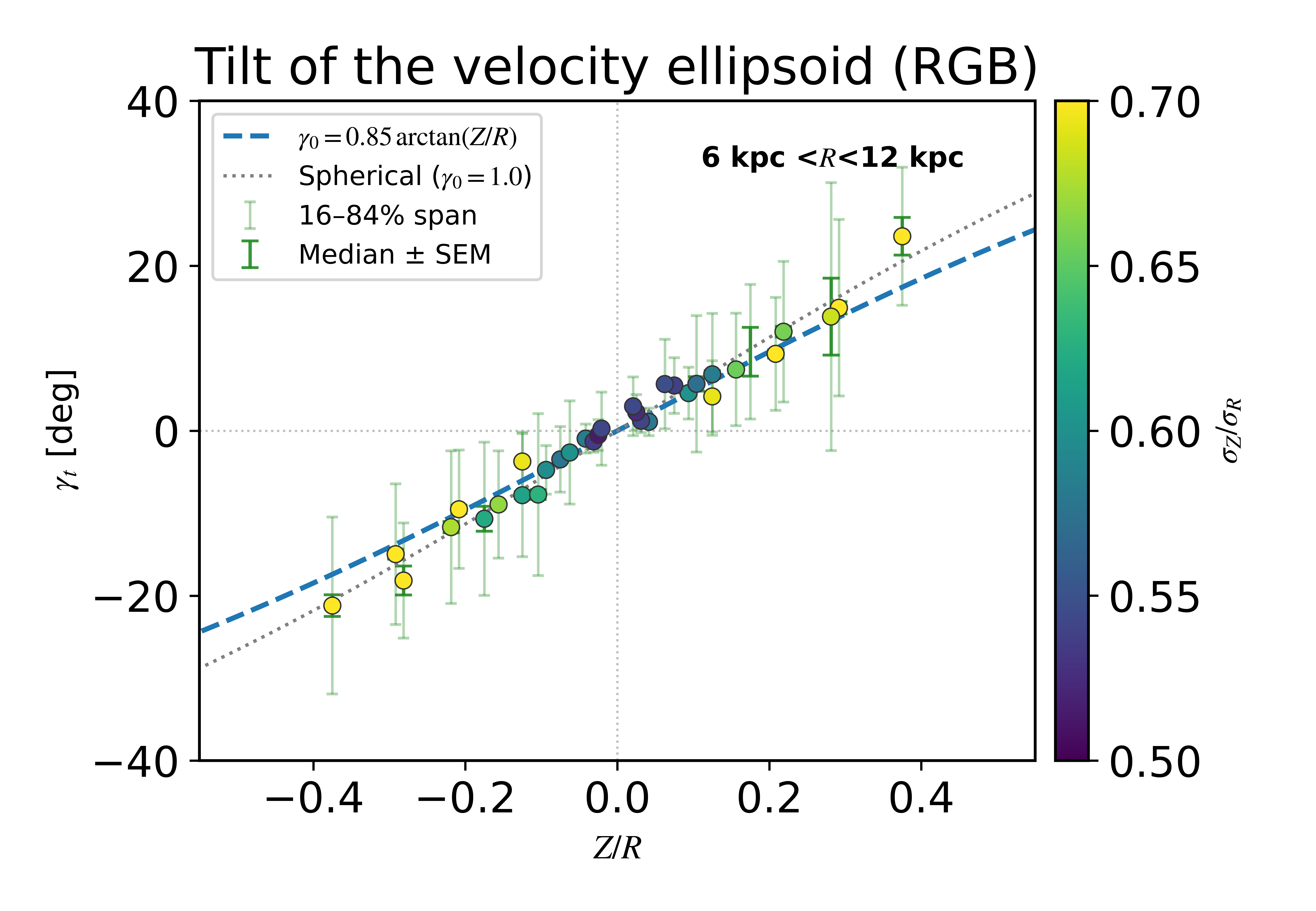} 
\caption{The vertical tilt of the velocity ellipsoid (\gamtilt{}) shown as a function of $Z/R$ for the RGB sample restricted to $6 < R < 12\text{ kpc}$. The dotted grey curve shows the expectation for $\gamtilt{}_0 = 1.0$, corresponding to a perfectly spherical velocity ellipsoid. The dashed blue curve shows the best-fit relation $\gamtilt{} = \gamtilt{}_0 \arctan(Z/R)$ with $\gamtilt{}_0 = 0.84 \pm 0.04$. Dark and light vertical error bars indicate the standard error of the median (SEM) and the 16th--84th percentile span, respectively. The solid points are colour coded by the dispersion ratio \sigratvert{}.}
\label{fig:verttilt2}
\end{figure} 

\begin{figure*}
\includegraphics[width=2.\columnwidth]{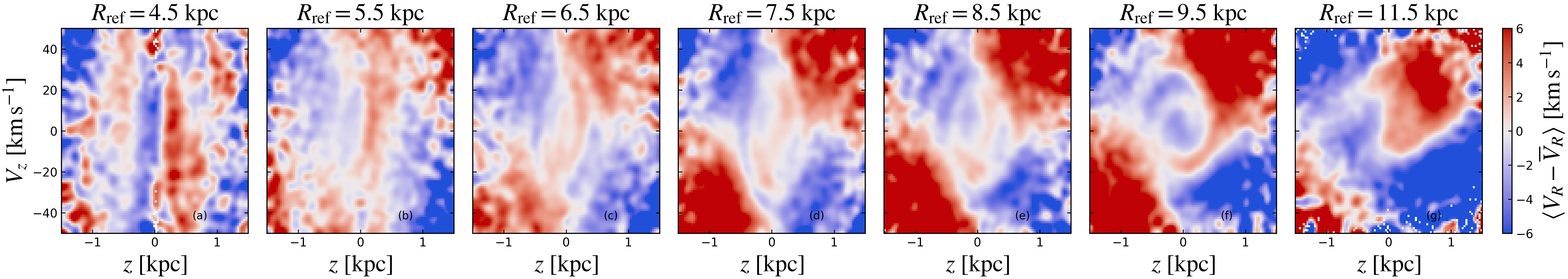} 
\caption{The $Z$--\vzgc{} plane colour-coded by the mean-subtracted radial velocity, $\langle \vrgc{} - \overline{\vrgc{}} \rangle$, from the inner to the outer disc within $|R - R_{\rm ref}| < 0.5\,\mathrm{kpc}$ in each panel. The quadrupole pattern is the kinematic signature of the velocity-ellipsoid tilt in the $(R, Z)$ plane; it is weak in the inner disc and becomes more coherent outward. The phase-spiral is also apparent within $|\zgc{}| < 0.5\,\mathrm{kpc}$.}\label{fig:tilt_ps}
\end{figure*}

\subsection{Tilt of the ellipsoid}
The mass distribution in the Galaxy and the flattening of the stellar halo are linked to the tilt of the velocity ellipsoid \gamtilt{}. Fig.~\ref{fig:verttilt} shows that the vertical tilt profiles for the RGB sample show a transition at around \rgal{}=5 kpc, inside of which \gamtilt{} remains relatively flat near the midplane before steepening at larger $|Z|$. Outside this radius (for $6 < R < 12$~kpc) however, the ellipsoid aligns more closely with the galactocentric radial vector. The parametrisation $\gamma_{\mathrm{t}} = \gamma_{0} \arctan(Z/R)$ assumes an axisymmetric static potential which is clearly not the case for the inner Galaxy (\rgal{} $< 5$~kpc) given the presence of the bar, but nevertheless in the outer disc can be used to approximate the ellipsoid's orientation (notwithstanding the presence of spirality). Fig.~\ref{fig:verttilt2} shows that in this region $\gamma_{0}= 0.85 \pm 0.04$. If instead we consider the inner bin at $R =4 $ kpc it drops to about $\gamma_{0}= 0.70$. Our best-fit value of $\gamma_{0}$ at $R>6$ kpc is thus consistent with previous local and more recent global determinations of $\gamma_{0}\sim 0.8$ \citep{binneytilt,BVW2015,He2026}. 

The tilt in the ellipsoid can also be seen more directly in the $(z, \vzgc{})$ plane in Fig.~\ref{fig:tilt_ps}, colour-coded by the mean-subtracted radial velocity $\langle \vrgc{} - \overline{\vrgc{}} \rangle$. As we move outward across radial annuli from $4.5$ to $11.5\,$kpc, a coherent quadrupole pattern emerges. This is because the velocity ellipsoid tilts in opposite senses above and below the midplane (Fig.~\ref{fig:verttilt}), inducing a correlation between \vzgc{} and \vrgc{} that flips sign across \zgc{}=0. This kinematic signature of velocity ellipsoid tilt was first pointed out in the solar neighbourhood by \citet{Bland-Hawthorn:2019} and in Fig.~\ref{fig:tilt_ps} we extend it from the inner to the outer disc. The phase-spiral first noted by \citet{Antoja2018} is also visible at the center of the panels, here particularly clear at $R=9.5$\kpc. 

However, a near-spherical alignment of the velocity ellipsoid ($\gamma_0 \to 1$) does not necessarily correspond to a spherical gravitational potential. The tilt angle is affected both by the flattening of the potential as well as the vertical gradient of the velocity dispersion ratio seen in Fig.~\ref{fig:dispers_R} \citep{2011MNRAS.413.1889B}. This is apparent in Fig.~\ref{fig:verttilt2} where near the midplane ($|Z/R| \approx 0$) the \gamtilt{} is small and the stars are radially anisotropic ($\sigma_z/\sigma_R \sim 0.50\text{--}0.57$), whereas at larger $|Z/R|$ where a kinematically hotter population dominates $\sigma_z/\sigma_R \sim 0.65\text{--}0.70$, the reduced radial anisotropy pushes the ellipsoid closer to spherical alignment without requiring a spherical potential. \citet{siebert08} showed that for a disc scale length $R_{d}\sim$ $2.5\text{--}2.7\,$kpc---consistent with recent RGB estimates \citep[$R_{d}\sim$ 2.66 kpc]{Khanna:2025}---a vertical tilt as measured here would require the halo potential to be mildly oblate.

\section{Summary \& Outlook} 
In this paper we laid out a comprehensive methodology to model the 3D velocity distribution and its ellipsoid across the Milky Way disc, accounting for both observational uncertainties and velocity correlations. As a first application, we mapped the in-plane and vertical orientation of the velocity ellipsoid for both young (100~Myr) and older giants (Gyr) using \gdrthree{}. Crucially, we isolated regions of high-confidence ($|\phi'|<35^\circ$) after accounting for systematic imprints on kinematic maps (mainly) due to distance uncertainties. Within the valid regions both the young and the old populations exhibit non-zero vertex deviation $|\lv{}| < 30^\circ$, and share a prominent radial sign reversal across the Galactic bar's outer Lindblad resonance ($R_{\rm OLR} \approx 9.7\,\mathrm{kpc}$), which is sharper in the older RGB sample. In general the \lv{} maps show high degree of substructure, but these are not found to be clearly correlated with the positions of the known spiral arms in the Milky Way. While variation of the vertex deviation across known spiral arms remains inconclusive, the patterns observed are likely due to an interplay between the dominant bar and spiral perturbations in the disc. 

Off the Galactic plane, we find that the RGB velocity ellipsoid transitions from a nearly flat alignment inside $R < 6\,\mathrm{kpc}$ near the Galactic midplane, to an orientation over $6 < R < 12\,\mathrm{kpc}$ nearly consistent with a spherical potential, the vertical tilt scaling as $\gamma_{\mathrm{t}} = (0.84 \pm 0.04)\arctan(Z/R)$. The vertical tilt is also mapped as a coherent quadrupole signature in the $(Z, \vzgc{})$ plane.

With the upcoming Gaia DR4 \citep{Brown:2025} and complementary spectroscopic datasets such as 4MOST/WEAVE \citep{2019Msngr.175....3D,2024MNRAS.530.2688J}, we hope to substantially extend the high-confidence region over which our methodology could be applied to in order to trace the velocity ellipsoid as a function of both kinematics and chemistry.

\begin{acknowledgements}
SK, RD and EP were supported in part by the Italian Space Agency (ASI) through contract ASI-INAF 2025-10-HH.0 to the National Institute for Astrophysics (INAF). SK \& RD also acknowledge support from the European Union's Horizon 2020 research and innovation program under the GaiaUnlimited project (grant agreement No 101004110). SK acknowledges use of the INAF PLEIADI@IRA computing resources.
S.R.F. acknowledges the financial support by the Swedish National Space Agency Senior career grant with number 2025-00181, and the Spanish Ministry of Science and Innovation through the research grants: PID2021-123417OBI00, funded by MCIN/AEI/10.13039/501100011033/FEDER, EU; PCI2022-135023-2, funded by MCIN/AEI/10.13039/501100011033 and the EU “NextGenerationEU” / PRTR; and PID2024-157374OBI00, funded by MI-CIU/AEI/10.13039/501100011033/FEDER, EU. J.A.S.H is supported by UKRI Ernest Rutherford Fellowship ST/Z510245/1. O.J.A acknowledges funding from ``Swedish National Space Agency 2023-00154 David Hobbs The GaiaNIR Mission'' and ``Swedish National Space Agency 2023-00137 David Hobbs The Extended Gaia Mission''. M.R.G., M.S. and T.S.T. acknowledge that this work was (partially) supported by the Spanish MICIN/AEI/10.13039/501100011033 and by "ERDF A way of making Europe" by the European Union through grants PID2021-122842OB-C21 and PID2024-157964OB-C21, the Institute of Cosmos Sciences University of Barcelona (ICCUB, Unidad de Excelencia María de Maeztu) through grant CEX2024-001451-M and the project 2021-SGR-00679 GRC de l’Agència de Gestió d’Ajuts Universitaris i de Recerca (Generalitat de Catalunya).
T.S.T. acknowledges that this work was partially supported by the FI-STEP predoctoral grant program of the Department of Research and Universities of the Generalitat de Catalunya, co-funded by the European Social Fund Plus (reference number: 2025 STEP 00196). 
This work has made use of data from the European Space Agency (ESA) mission \gaia\ (\url{https://www.cosmos.esa.int/gaia}), processed by the \gaia\
Data Processing and Analysis Consortium (DPAC, \url{https://www.cosmos.esa.int/web/gaia/dpac/consortium}). Funding for the DPAC has been provided by national institutions, in particular the institutions participating in the \gaia\ Multilateral Agreement. 
\end{acknowledgements}

   \bibliographystyle{aa} 
   \bibliography{mybib} 

\begin{thebibliography}{83}
\expandafter\ifx\csname natexlab\endcsname\relax\def\natexlab#1{#1}\fi

\bibitem[{{Andrae} {et~al.}(2023){Andrae}, {Rix}, \& {Chandra}}]{Andrae:2023}
{Andrae}, R., {Rix}, H.-W., \& {Chandra}, V. 2023, arXiv e-prints, arXiv:2302.02611

\bibitem[{{Anguiano} {et~al.}(2018){Anguiano}, {Majewski}, {Freeman}, {Mitschang}, \& {Smith}}]{Anguiano2018}
{Anguiano}, B., {Majewski}, S.~R., {Freeman}, K.~C., {Mitschang}, A.~W., \& {Smith}, M.~C. 2018, \mnras, 474, 854

\bibitem[{{Antoja} {et~al.}(2018){Antoja}, {Helmi}, {Romero-G{\'o}mez}, {Katz}, {Babusiaux}, {Drimmel}, {Evans}, {Figueras}, {Poggio}, {Reyl{\'e}}, {Robin}, {Seabroke}, \& {Soubiran}}]{Antoja2018}
{Antoja}, T., {Helmi}, A., {Romero-G{\'o}mez}, M., {et~al.} 2018, \nat, 561, 360

\bibitem[{{Athanassoula} {et~al.}(2009){Athanassoula}, {Romero-G{\'o}mez}, {Bosma}, \& {Masdemont}}]{Athanassoula:2009}
{Athanassoula}, E., {Romero-G{\'o}mez}, M., {Bosma}, A., \& {Masdemont}, J.~J. 2009, \mnras, 400, 1706

\bibitem[{{Baba} {et~al.}(2013){Baba}, {Saitoh}, \& {Wada}}]{Baba:2013}
{Baba}, J., {Saitoh}, T.~R., \& {Wada}, K. 2013, \apj, 763, 46

\bibitem[{{Bailer-Jones} {et~al.}(2021){Bailer-Jones}, {Rybizki}, {Fouesneau}, {Demleitner}, \& {Andrae}}]{CBJ2021}
{Bailer-Jones}, C.~A.~L., {Rybizki}, J., {Fouesneau}, M., {Demleitner}, M., \& {Andrae}, R. 2021, \aj, 161, 147

\bibitem[{{Binney} {et~al.}(2014){Binney}, {Burnett}, {Kordopatis}, {Steinmetz}, {Gilmore}, {Bienayme}, {Bland-Hawthorn}, {Famaey}, {Grebel}, {Helmi}, \& et~al.}]{binneytilt}
{Binney}, J., {Burnett}, B., {Kordopatis}, G., {et~al.} 2014, \mnras, 439, 1231

\bibitem[{{Binney} {et~al.}(1991){Binney}, {Gerhard}, {Stark}, {Bally}, \& {Uchida}}]{Binney:1991}
{Binney}, J., {Gerhard}, O.~E., {Stark}, A.~A., {Bally}, J., \& {Uchida}, K.~I. 1991, \mnras, 252, 210

\bibitem[{{Binney} \& {McMillan}(2011)}]{2011MNRAS.413.1889B}
{Binney}, J. \& {McMillan}, P. 2011, \mnras, 413, 1889

\bibitem[{{Binney} \& {Tremaine}(2008)}]{Binney2008}
{Binney}, J. \& {Tremaine}, S. 2008, {Galactic Dynamics: Second Edition}

\bibitem[{{Bland-Hawthorn} \& {Gerhard}(2016)}]{BlandHawthorn:2016}
{Bland-Hawthorn}, J. \& {Gerhard}, O. 2016, \araa, 54, 529

\bibitem[{{Bland-Hawthorn} \& {Maloney}(2002)}]{Bland-Hawthorn:2002}
{Bland-Hawthorn}, J. \& {Maloney}, P.~R. 2002, in Astronomical Society of the Pacific Conference Series, Vol. 254, Extragalactic Gas at Low Redshift, ed. J.~S. {Mulchaey} \& J.~T. {Stocke}, 267

\bibitem[{{Bland-Hawthorn} {et~al.}(2019){Bland-Hawthorn}, {Sharma}, {Tepper-Garcia}, {Binney}, {Freeman}, {Hayden}, {Kos}, {De Silva}, {Ellis}, {Lewis}, {Asplund}, {Buder}, {Casey}, {D'Orazi}, {Duong}, {Khanna}, {Lin}, {Lind}, {Martell}, {Ness}, {Simpson}, {Zucker}, {Zwitter}, {Kafle}, {Quillen}, {Ting}, \& {Wyse}}]{Bland-Hawthorn:2019}
{Bland-Hawthorn}, J., {Sharma}, S., {Tepper-Garcia}, T., {et~al.} 2019, \mnras, 486, 1167

\bibitem[{{Blitz} \& {Spergel}(1991)}]{blitzspergel91}
{Blitz}, L. \& {Spergel}, D.~N. 1991, \apj, 379, 631

\bibitem[{{Bovy} {et~al.}(2019){Bovy}, {Leung}, {Hunt}, {Mackereth}, {Garc{\'\i}a-Hern{\'a}ndez}, \& {Roman-Lopes}}]{Bovy2019}
{Bovy}, J., {Leung}, H.~W., {Hunt}, J. A.~S., {et~al.} 2019, \mnras, 490, 4740

\bibitem[{{Brown}(2025)}]{Brown:2025}
{Brown}, A. G.~A. 2025, arXiv e-prints, arXiv:2503.01533

\bibitem[{{B{\"u}denbender} {et~al.}(2015){B{\"u}denbender}, {van de Ven}, \& {Watkins}}]{BVW2015}
{B{\"u}denbender}, A., {van de Ven}, G., \& {Watkins}, L.~L. 2015, \mnras, 452, 956

\bibitem[{{Burke}(1957)}]{Burke:1957}
{Burke}, B.~F. 1957, \aj, 62, 90

\bibitem[{{Chemin}(2018)}]{2018chemin}
{Chemin}, L. 2018, \aap, 618, A121

\bibitem[{{Christiansen} \& {Hindman}(1952)}]{Christiansen:1952}
{Christiansen}, W.~N. \& {Hindman}, J.~V. 1952, Australian Journal of Scientific Research A Physical Sciences, 5, 437

\bibitem[{{de Jong} {et~al.}(2019){de Jong}, {Agertz}, {Berbel}, {Aird}, {Alexander}, {Amarsi}, {Anders}, {Andrae}, {Ansarinejad}, {Ansorge}, \& et~al.}]{2019Msngr.175....3D}
{de Jong}, R.~S., {Agertz}, O., {Berbel}, A.~A., {et~al.} 2019, The Messenger, 175, 3

\bibitem[{{Debattista} \& {Sellwood}(2000)}]{Debattista:2000}
{Debattista}, V.~P. \& {Sellwood}, J.~A. 2000, \apj, 543, 704

\bibitem[{{Dmytrenko} {et~al.}(2025){Dmytrenko}, {Fedorov}, {Akhmetov}, {Velichko}, {Denyshchenko}, {Khramtsov}, {Vavilova}, {Dobrycheva}, {Sergijenko}, \& {Kompaniiets}}]{Dmytrenko:2025}
{Dmytrenko}, A.~M., {Fedorov}, P.~N., {Akhmetov}, V.~S., {et~al.} 2025, \mnras, 542, 2542

\bibitem[{{D'Onghia} {et~al.}(2013){D'Onghia}, {Vogelsberger}, \& {Hernquist}}]{Donghia:2013}
{D'Onghia}, E., {Vogelsberger}, M., \& {Hernquist}, L. 2013, \apj, 766, 34

\bibitem[{{Drimmel}(2000)}]{Drimmel2000}
{Drimmel}, R. 2000, \aap, 358, L13

\bibitem[{{Drimmel} {et~al.}(2025){Drimmel}, {Khanna}, {Poggio}, \& {Skowron}}]{Drimmel:2025}
{Drimmel}, R., {Khanna}, S., {Poggio}, E., \& {Skowron}, D.~M. 2025, \aap, 698, A230

\bibitem[{{Everall} {et~al.}(2019){Everall}, {Evans}, {Belokurov}, \& {Sch{\"o}nrich}}]{2019MNRAS.489..910E}
{Everall}, A., {Evans}, N.~W., {Belokurov}, V., \& {Sch{\"o}nrich}, R. 2019, \mnras, 489, 910

\bibitem[{{Foreman-Mackey} {et~al.}(2013){Foreman-Mackey}, {Hogg}, {Lang}, \& {Goodman}}]{2013Foreman}
{Foreman-Mackey}, D., {Hogg}, D.~W., {Lang}, D., \& {Goodman}, J. 2013, \pasp, 125, 306

\bibitem[{{Frankel} {et~al.}(2020){Frankel}, {Sanders}, {Ting}, \& {Rix}}]{Frankel:2020}
{Frankel}, N., {Sanders}, J., {Ting}, Y.-S., \& {Rix}, H.-W. 2020, \apj, 896, 15

\bibitem[{{Funakoshi} {et~al.}(2024){Funakoshi}, {Matsunaga}, {Kawata}, {Baba}, {Taniguchi}, \& {Fujii}}]{Funakoshi:2024}
{Funakoshi}, N., {Matsunaga}, N., {Kawata}, D., {et~al.} 2024, \mnras, 533, 4324

\bibitem[{{Gaia Collaboration} {et~al.}(2018){Gaia Collaboration}, {Brown}, {Vallenari}, {Prusti}, {de Bruijne}, {Babusiaux}, {Bailer-Jones}, {Biermann}, {Evans}, {Eyer}, {Jansen}, {Jordi}, {Klioner}, {Lammers}, {Lindegren}, {Luri}, {Mignard}, {Panem}, {Pourbaix}, {Randich}, {Sartoretti}, {Siddiqui}, {Soubiran}, {van Leeuwen}, {Walton}, {Arenou}, {Bastian}, {Cropper}, {Drimmel}, {Katz}, {Lattanzi}, {Bakker}, {Cacciari}, {Casta{\~n}eda}, {Chaoul}, {Cheek}, {De Angeli}, {Fabricius}, {Guerra}, {Holl}, {Masana}, {Messineo}, {Mowlavi}, {Nienartowicz}, {Panuzzo}, {Portell}, {Riello}, {Seabroke}, {Tanga}, {Th{\'e}venin}, {Gracia-Abril}, {Comoretto}, {Garcia-Reinaldos}, {Teyssier}, {Altmann}, {Andrae}, {Audard}, {Bellas-Velidis}, {Benson}, {Berthier}, {Blomme}, {Burgess}, {Busso}, {Carry}, {Cellino}, {Clementini}, {Clotet}, {Creevey}, {Davidson}, {De Ridder}, {Delchambre}, {Dell'Oro}, {Ducourant}, {Fern{\'a}ndez-Hern{\'a}ndez}, {Fouesneau}, {Fr{\'e}mat}, {Galluccio}, {Garc{\'\i}a-Torres},
  {Gonz{\'a}lez-N{\'u}{\~n}ez}, {Gonz{\'a}lez-Vidal}, {Gosset}, {Guy}, {Halbwachs}, {Hambly}, {Harrison}, {Hern{\'a}ndez}, {Hestroffer}, {Hodgkin}, {Hutton}, {Jasniewicz}, {Jean-Antoine-Piccolo}, {Jordan}, {Korn}, {Krone-Martins}, {Lanzafame}, {Lebzelter}, {L{\"o}ffler}, {Manteiga}, {Marrese}, {Mart{\'\i}n-Fleitas}, {Moitinho}, {Mora}, {Muinonen}, {Osinde}, {Pancino}, {Pauwels}, {Petit}, {Recio-Blanco}, {Richards}, {Rimoldini}, {Robin}, {Sarro}, {Siopis}, {Smith}, {Sozzetti}, {S{\"u}veges}, {Torra}, {van Reeven}, {Abbas}, {Abreu Aramburu}, {Accart}, {Aerts}, {Altavilla}, {{\'A}lvarez}, {Alvarez}, {Alves}, {Anderson}, {Andrei}, {Anglada Varela}, {Antiche}, {Antoja}, {Arcay}, {Astraatmadja}, {Bach}, {Baker}, {Balaguer-N{\'u}{\~n}ez}, {Balm}, {Barache}, {Barata}, {Barbato}, {Barblan}, {Barklem}, {Barrado}, {Barros}, {Barstow}, {Bartholom{\'e} Mu{\~n}oz}, {Bassilana}, {Becciani}, {Bellazzini}, {Berihuete}, {Bertone}, {Bianchi}, {Bienaym{\'e}}, {Blanco-Cuaresma}, {Boch}, {Boeche}, {Bombrun}, {Borrachero},
  {Bossini}, {Bouquillon}, {Bourda}, {Bragaglia}, {Bramante}, {Breddels}, {Bressan}, {Brouillet}, {Br{\"u}semeister}, {Brugaletta}, {Bucciarelli}, {Burlacu}, {Busonero}, {Butkevich}, {Buzzi}, {Caffau}, {Cancelliere}, {Cannizzaro}, {Cantat-Gaudin}, {Carballo}, {Carlucci}, {Carrasco}, {Casamiquela}, {Castellani}, {Castro-Ginard}, {Charlot}, {Chemin}, {Chiavassa}, {Cocozza}, {Costigan}, {Cowell}, {Crifo}, {Crosta}, {Crowley}, {Cuypers}, {Dafonte}, {Damerdji}, {Dapergolas}, {David}, {David}, {de Laverny}, {De Luise}, {De March}, {de Martino}, {de Souza}, {de Torres}, {Debosscher}, {del Pozo}, {Delbo}, {Delgado}, {Delgado}, {Di Matteo}, {Diakite}, {Diener}, {Distefano}, {Dolding}, {Drazinos}, {Dur{\'a}n}, {Edvardsson}, {Enke}, {Eriksson}, {Esquej}, {Eynard Bontemps}, {Fabre}, {Fabrizio}, {Faigler}, {Falc{\~a}o}, {Farr{\`a}s Casas}, {Federici}, {Fedorets}, {Fernique}, {Figueras}, {Filippi}, {Findeisen}, {Fonti}, {Fraile}, {Fraser}, {Fr{\'e}zouls}, {Gai}, {Galleti}, {Garabato}, {Garc{\'\i}a-Sedano}, {Garofalo},
  {Garralda}, {Gavel}, {Gavras}, {Gerssen}, {Geyer}, {Giacobbe}, {Gilmore}, {Girona}, {Giuffrida}, {Glass}, {Gomes}, {Granvik}, {Gueguen}, {Guerrier}, {Guiraud}, {Guti{\'e}rrez-S{\'a}nchez}, {Haigron}, {Hatzidimitriou}, {Hauser}, {Haywood}, {Heiter}, {Helmi}, {Heu}, {Hilger}, {Hobbs}, {Hofmann}, {Holland}, {Huckle}, {Hypki}, {Icardi}, {Jan{\ss}en}, {Jevardat de Fombelle}, {Jonker}, {Juh{\'a}sz}, {Julbe}, {Karampelas}, {Kewley}, {Klar}, {Kochoska}, {Kohley}, {Kolenberg}, {Kontizas}, {Kontizas}, {Koposov}, {Kordopatis}, {Kostrzewa-Rutkowska}, {Koubsky}, {Lambert}, {Lanza}, {Lasne}, {Lavigne}, {Le Fustec}, {Le Poncin-Lafitte}, {Lebreton}, {Leccia}, {Leclerc}, {Lecoeur-Taibi}, {Lenhardt}, {Leroux}, {Liao}, {Licata}, {Lindstr{\o}m}, {Lister}, {Livanou}, {Lobel}, {L{\'o}pez}, {Managau}, {Mann}, {Mantelet}, {Marchal}, {Marchant}, {Marconi}, {Marinoni}, {Marschalk{\'o}}, {Marshall}, {Martino}, {Marton}, {Mary}, {Massari}, {Matijevi{\v{c}}}, {Mazeh}, {McMillan}, {Messina}, {Michalik}, {Millar}, {Molina}, {Molinaro},
  {Moln{\'a}r}, {Montegriffo}, {Mor}, {Morbidelli}, {Morel}, {Morris}, {Mulone}, {Muraveva}, {Musella}, {Nelemans}, {Nicastro}, {Noval}, {O'Mullane}, {Ord{\'e}novic}, {Ord{\'o}{\~n}ez-Blanco}, {Osborne}, {Pagani}, {Pagano}, {Pailler}, {Palacin}, {Palaversa}, {Panahi}, {Pawlak}, {Piersimoni}, {Pineau}, {Plachy}, {Plum}, {Poggio}, {Poujoulet}, {Pr{\v{s}}a}, {Pulone}, {Racero}, {Ragaini}, {Rambaux}, {Ramos-Lerate}, {Regibo}, {Reyl{\'e}}, {Riclet}, {Ripepi}, {Riva}, {Rivard}, {Rixon}, {Roegiers}, {Roelens}, {Romero-G{\'o}mez}, {Rowell}, {Royer}, {Ruiz-Dern}, {Sadowski}, {Sagrist{\`a} Sell{\'e}s}, {Sahlmann}, {Salgado}, {Salguero}, {Sanna}, {Santana-Ros}, {Sarasso}, {Savietto}, {Schultheis}, {Sciacca}, {Segol}, {Segovia}, {S{\'e}gransan}, {Shih}, {Siltala}, {Silva}, {Smart}, {Smith}, {Solano}, {Solitro}, {Sordo}, {Soria Nieto}, {Souchay}, {Spagna}, {Spoto}, {Stampa}, {Steele}, {Steidelm{\"u}ller}, {Stephenson}, {Stoev}, {Suess}, {Surdej}, {Szabados}, {Szegedi-Elek}, {Tapiador}, {Taris}, {Tauran}, {Taylor},
  {Teixeira}, {Terrett}, {Teyssandier}, {Thuillot}, {Titarenko}, {Torra Clotet}, {Turon}, {Ulla}, {Utrilla}, {Uzzi}, {Vaillant}, {Valentini}, {Valette}, {van Elteren}, {Van Hemelryck}, {van Leeuwen}, {Vaschetto}, {Vecchiato}, {Veljanoski}, {Viala}, {Vicente}, {Vogt}, {von Essen}, {Voss}, {Votruba}, {Voutsinas}, {Walmsley}, {Weiler}, {Wertz}, {Wevers}, {Wyrzykowski}, {Yoldas}, {{\v{Z}}erjal}, {Ziaeepour}, {Zorec}, {Zschocke}, {Zucker}, {Zurbach}, \& {Zwitter}}]{GaiaDR2_Brown}
{Gaia Collaboration}, {Brown}, A.~G.~A., {Vallenari}, A., {et~al.} 2018, \aap, 616, A1

\bibitem[{{Gaia Collaboration} {et~al.}(2021){Gaia Collaboration}, {Brown}, {Vallenari}, {Prusti}, {de Bruijne}, {Babusiaux}, {Biermann}, {Creevey}, {Evans}, {Eyer}, \& et~al.}]{GaiaCollaboration:2021release}
{Gaia Collaboration}, {Brown}, A.~G.~A., {Vallenari}, A., {et~al.} 2021, \aap, 649, A1

\bibitem[{{Gaia Collaboration} {et~al.}(2016){Gaia Collaboration}, {Brown}, {Vallenari}, {Prusti}, {de Bruijne}, {Mignard}, {Drimmel}, {Babusiaux}, {Bailer-Jones}, {Bastian}, \& et~al.}]{GaiaCollaboration:2016}
{Gaia Collaboration}, {Brown}, A.~G.~A., {Vallenari}, A., {et~al.} 2016, \aap, 595, A2

\bibitem[{{Gaia Collaboration} {et~al.}(2023){Gaia Collaboration}, {Drimmel}, {Romero-G{\'o}mez}, {Chemin}, {Ramos}, {Poggio}, {Ripepi}, {Andrae}, {Blomme}, {Cantat-Gaudin}, \& et~al.}]{Drimmel23_gaia}
{Gaia Collaboration}, {Drimmel}, R., {Romero-G{\'o}mez}, M., {et~al.} 2023, \aap, 674, A37

\bibitem[{{Gaia Collaboration} {et~al.}(2022){Gaia Collaboration}, {Vallenari, A.}, {Brown, A.G.A.}, {Prusti, T.}, \& {et al.}}]{gdr3_vallenari}
{Gaia Collaboration}, {Vallenari, A.}, {Brown, A.G.A.}, {Prusti, T.}, \& {et al.} 2022, A\&A

\bibitem[{{Georgelin} \& {Georgelin}(1976)}]{Georgelin:1976}
{Georgelin}, Y.~M. \& {Georgelin}, Y.~P. 1976, \aap, 49, 57

\bibitem[{{Grand} {et~al.}(2016){Grand}, {Springel}, {Kawata}, {Minchev}, {S{\'a}nchez-Bl{\'a}zquez}, {G{\'o}mez}, {Marinacci}, {Pakmor}, \& {Campbell}}]{Grand:2016}
{Grand}, R. J.~J., {Springel}, V., {Kawata}, D., {et~al.} 2016, \mnras, 460, L94

\bibitem[{{GRAVITY Collaboration} {et~al.}(2021){GRAVITY Collaboration}, {Abuter}, {Aimar}, {Amorim}, {Ball}, {Baub{\"o}ck}, {Berger}, {Bonnet}, {Bourdarot}, {Brandner}, {Cardoso}, {Cl{\'e}net}, {Dallilar}, {Davies}, {de Zeeuw}, {Dexter}, {Drescher}, {Eisenhauer}, {F{\"o}rster Schreiber}, {Foschi}, {Garcia}, {Gao}, {Gendron}, {Genzel}, {Gillessen}, {Habibi}, {Haubois}, {Hei{\ss}el}, {Henning}, {Hippler}, {Horrobin}, {Jochum}, {Jocou}, {Kaufer}, {Kervella}, {Lacour}, {Lapeyr{\`e}re}, {Le Bouquin}, {L{\'e}na}, {Lutz}, {Ott}, {Paumard}, {Perraut}, {Perrin}, {Pfuhl}, {Rabien}, {Shangguan}, {Shimizu}, {Scheithauer}, {Stadler}, {Stephens}, {Straub}, {Straubmeier}, {Sturm}, {Tacconi}, {Tristram}, {Vincent}, {von Fellenberg}, {Widmann}, {Wieprecht}, {Wiezorrek}, {Woillez}, {Yazici}, {Young}, \& {Zins}}]{GRAVITY2021}
{GRAVITY Collaboration}, {Abuter}, R., {Aimar}, N., {et~al.} 2021, arXiv e-prints, arXiv:2112.07478

\bibitem[{{Hagen} {et~al.}(2019){Hagen}, {Helmi}, {de Zeeuw}, \& {Posti}}]{Hagen:2019}
{Hagen}, J.~H.~J., {Helmi}, A., {de Zeeuw}, P.~T., \& {Posti}, L. 2019, \aap, 629, A70

\bibitem[{{He} {et~al.}(2026{\natexlab{a}}){He}, {Yang}, {Li}, \& {Sun}}]{He:2026}
{He}, Z., {Yang}, R., {Li}, H., \& {Sun}, W. 2026{\natexlab{a}}, arXiv e-prints, arXiv:2610.15349

\bibitem[{{He} {et~al.}(2026{\natexlab{b}}){He}, {Yang}, {Li}, \& {Sun}}]{He2026}
{He}, Z., {Yang}, R., {Li}, H., \& {Sun}, W. 2026{\natexlab{b}}, arXiv e-prints, arXiv:2610.15349

\bibitem[{{Hou} \& {Han}(2014)}]{Hou:2014}
{Hou}, L.~G. \& {Han}, J.~L. 2014, \aap, 569, A125

\bibitem[{{Hunt} {et~al.}(2019){Hunt}, {Bub}, {Bovy}, {Mackereth}, {Trick}, \& {Kawata}}]{Hunt:2019}
{Hunt}, J. A.~S., {Bub}, M.~W., {Bovy}, J., {et~al.} 2019, \mnras, 490, 1026

\bibitem[{{Hunt} {et~al.}(2026){Hunt}, {Petersen}, {Weinberg}, {Johnston}, {Bernet}, {Daniel}, {Hyman}, {Price-Whelan}, \& {Arora}}]{Hunt:2026}
{Hunt}, J. A.~S., {Petersen}, M.~S., {Weinberg}, M.~D., {et~al.} 2026, \mnras, 545, staf2118

\bibitem[{{Hunt} \& {Vasiliev}(2025)}]{HuntVasilev:2025}
{Hunt}, J. A.~S. \& {Vasiliev}, E. 2025, \nar, 100, 101721

\bibitem[{{Jim{\'e}nez-Arranz} {et~al.}(2026){Jim{\'e}nez-Arranz}, {Sch{\"o}lch}, {Khanna}, {Chemin}, {Romero-G{\'o}mez}, {Hunt}, {Drimmel}, {Poggio}, {Hobbs}, {McMillan}, {Henum}, \& {Church}}]{2026oscar_bar}
{Jim{\'e}nez-Arranz}, {\'O}., {Sch{\"o}lch}, M., {Khanna}, S., {et~al.} 2026, arXiv e-prints, arXiv:2604.18329

\bibitem[{{Jin} {et~al.}(2024){Jin}, {Trager}, {Dalton}, {Aguerri}, {Drew}, {Falc{\'o}n-Barroso}, {G{\"a}nsicke}, {Hill}, {Iovino}, {Pieri}, \& et~al.}]{2024MNRAS.530.2688J}
{Jin}, S., {Trager}, S.~C., {Dalton}, G.~B., {et~al.} 2024, \mnras, 530, 2688

\bibitem[{{Julian} \& {Toomre}(1966)}]{JulianToomre:1966}
{Julian}, W.~H. \& {Toomre}, A. 1966, \apj, 146, 810

\bibitem[{{Kerr}(1957)}]{Kerr:1957}
{Kerr}, F.~J. 1957, \aj, 62, 93

\bibitem[{{Khanna} {et~al.}(2022){Khanna}, {Sharma}, {Bland-Hawthorn}, \& {Hayden}}]{Khanna:2022}
{Khanna}, S., {Sharma}, S., {Bland-Hawthorn}, J., \& {Hayden}, M. 2022, arXiv e-prints, arXiv:2204.13672

\bibitem[{{Khanna} {et~al.}(2025){Khanna}, {Yu}, {Drimmel}, {Poggio}, {Cantat-Gaudin}, {Castro-Ginard}, {Kurbatov}, {Belokurov}, {Brown}, {Fouesneau}, {Casey}, \& {Rix}}]{Khanna:2025}
{Khanna}, S., {Yu}, J., {Drimmel}, R., {et~al.} 2025, \aap, 701, A270

\bibitem[{{Levine} {et~al.}(2006){Levine}, {Blitz}, \& {Heiles}}]{Levine06}
{Levine}, E.~S., {Blitz}, L., \& {Heiles}, C. 2006, Science, 312, 1773

\bibitem[{{Lin} \& {Shu}(1964)}]{LinShu1964}
{Lin}, C.~C. \& {Shu}, F.~H. 1964, \apj, 140, 646

\bibitem[{{Lin} {et~al.}(1969){Lin}, {Yuan}, \& {Shu}}]{Lin1969}
{Lin}, C.~C., {Yuan}, C., \& {Shu}, F.~H. 1969, \apj, 155, 721

\bibitem[{{Masset} \& {Tagger}(1997)}]{Masset:1997}
{Masset}, F. \& {Tagger}, M. 1997, \aap, 318, 747

\bibitem[{{Minchev} {et~al.}(2012){Minchev}, {Famaey}, {Quillen}, {Di Matteo}, {Combes}, {Vlaji{\'c}}, {Erwin}, \& {Bland-Hawthorn}}]{Minchev:2012}
{Minchev}, I., {Famaey}, B., {Quillen}, A.~C., {et~al.} 2012, \aap, 548, A126

\bibitem[{{Monari} {et~al.}(2013){Monari}, {Antoja}, \& {Helmi}}]{Monari2013}
{Monari}, G., {Antoja}, T., \& {Helmi}, A. 2013, arXiv e-prints, arXiv:1306.2632

\bibitem[{{Monari} {et~al.}(2016){Monari}, {Famaey}, {Siebert}, {Grand}, {Kawata}, \& {Boily}}]{Monari:2016}
{Monari}, G., {Famaey}, B., {Siebert}, A., {et~al.} 2016, \mnras, 461, 3835

\bibitem[{{Morgan} {et~al.}(1953){Morgan}, {Whitford}, \& {Code}}]{Morgan1953}
{Morgan}, W.~W., {Whitford}, A.~E., \& {Code}, A.~D. 1953, \apj, 118, 318

\bibitem[{{Okuda} {et~al.}(1977){Okuda}, {Maihara}, {Oda}, \& {Sugiyama}}]{Okuda:1977}
{Okuda}, H., {Maihara}, T., {Oda}, N., \& {Sugiyama}, T. 1977, \nat, 265, 515

\bibitem[{{Oort} {et~al.}(1958){Oort}, {Kerr}, \& {Westerhout}}]{Oort:1958}
{Oort}, J.~H., {Kerr}, F.~J., \& {Westerhout}, G. 1958, \mnras, 118, 379

\bibitem[{{Poggio} {et~al.}(2021){Poggio}, {Drimmel}, {Cantat-Gaudin}, {Ramos}, {Ripepi}, {Zari}, {Andrae}, {Blomme}, {Chemin}, {Clementini}, {Figueras}, {Fouesneau}, {Fr{\'e}mat}, {Lobel}, {Marshall}, {Muraveva}, \& {Romero-G{\'o}mez}}]{Poggio:2021}
{Poggio}, E., {Drimmel}, R., {Cantat-Gaudin}, T., {et~al.} 2021, \aap, 651, A104

\bibitem[{{Poggio} {et~al.}(2026){Poggio}, {Drimmel}, {Khanna}, {Andrae}, \& {Lattanzi}}]{Poggio:2026}
{Poggio}, E., {Drimmel}, R., {Khanna}, S., {Andrae}, R., \& {Lattanzi}, M.~G. 2026, arXiv e-prints, arXiv:2605.12603

\bibitem[{{Poggio} {et~al.}(2025){Poggio}, {Khanna}, {Drimmel}, {Zari}, {D'Onghia}, {Lattanzi}, {Palicio}, {Recio-Blanco}, \& {Thulasidharan}}]{Poggio:2025}
{Poggio}, E., {Khanna}, S., {Drimmel}, R., {et~al.} 2025, \aap, 699, A199

\bibitem[{{Posti} {et~al.}(2018){Posti}, {Helmi}, {Veljanoski}, \& {Breddels}}]{2018A&A...615A..70P}
{Posti}, L., {Helmi}, A., {Veljanoski}, J., \& {Breddels}, M.~A. 2018, \aap, 615, A70

\bibitem[{{Reid} \& {Brunthaler}(2020)}]{Reid2020}
{Reid}, M.~J. \& {Brunthaler}, A. 2020, \apj, 892, 39

\bibitem[{{Reid} {et~al.}(2019){Reid}, {Menten}, {Brunthaler}, {Zheng}, {Dame}, {Xu}, {Li}, {Sakai}, {Wu}, {Immer}, {Zhang}, {Sanna}, {Moscadelli}, {Rygl}, {Bartkiewicz}, {Hu}, {Quiroga-Nu{\~n}ez}, \& {van Langevelde}}]{Reid2019}
{Reid}, M.~J., {Menten}, K.~M., {Brunthaler}, A., {et~al.} 2019, \apj, 885, 131

\bibitem[{{Roca-F{\`a}brega} {et~al.}(2014){Roca-F{\`a}brega}, {Antoja}, {Figueras}, {Valenzuela}, {Romero-G{\'o}mez}, \& {Pichardo}}]{Roca-Fabrega:2014}
{Roca-F{\`a}brega}, S., {Antoja}, T., {Figueras}, F., {et~al.} 2014, \mnras, 440, 1950

\bibitem[{{Romero-G{\'o}mez} {et~al.}(2007){Romero-G{\'o}mez}, {Athanassoula}, {Masdemont}, \& {Garc{\'\i}a-G{\'o}mez}}]{RomeroGomez:2007}
{Romero-G{\'o}mez}, M., {Athanassoula}, E., {Masdemont}, J.~J., \& {Garc{\'\i}a-G{\'o}mez}, C. 2007, \aap, 472, 63

\bibitem[{{Sellwood} \& {Carlberg}(2014)}]{Sellwood:2014}
{Sellwood}, J.~A. \& {Carlberg}, R.~G. 2014, \apj, 785, 137

\bibitem[{{Sellwood} \& {Masters}(2022)}]{Sellwood:2022}
{Sellwood}, J.~A. \& {Masters}, K.~L. 2022, \araa, 60 [\eprint[arXiv]{2110.05615}]

\bibitem[{{Sharma} {et~al.}(2021){Sharma}, {Hayden}, {Bland-Hawthorn}, {Stello}, {Buder}, {Zinn}, {Kallinger}, {Asplund}, {De Silva}, {D'Orazi}, {Freeman}, {Kos}, {Lewis}, {Lin}, {Lind}, {Martell}, {Simpson}, {Wittenmyer}, {Zucker}, {Zwitter}, {Chen}, {Cotar}, {Esdaile}, {Hon}, {Horner}, {Huber}, {Kafle}, {Khanna}, {Ting}, {Nataf}, {Nordlander}, {Saadon}, {Tepper-Garcia}, {Tinney}, {Traven}, {Watson}, {Wright}, \& {Wyse}}]{Sharma21_veldisp}
{Sharma}, S., {Hayden}, M.~R., {Bland-Hawthorn}, J., {et~al.} 2021, \mnras, 506, 1761

\bibitem[{{Shu}(2016)}]{Shu:2016}
{Shu}, F.~H. 2016, \araa, 54, 667

\bibitem[{{Siebert} {et~al.}(2008){Siebert}, {Bienaym{\'e}}, {Binney}, {Bland-Hawthorn}, {Campbell}, {Freeman}, {Gibson}, {Gilmore}, {Grebel}, {Helmi}, \& et~al.}]{siebert08}
{Siebert}, A., {Bienaym{\'e}}, O., {Binney}, J., {et~al.} 2008, \mnras, 391, 793

\bibitem[{{Soler-Terricabras} {et~al.}(2026{\natexlab{a}}){Soler-Terricabras}, {Roca-F{\`a}brega}, \& {Romero-G{\'o}mez}}]{soler-terricabras26c}
{Soler-Terricabras}, T., {Roca-F{\`a}brega}, S., \& {Romero-G{\'o}mez}, M. 2026{\natexlab{a}}, \aap, 713, A289

\bibitem[{{Soler-Terricabras} {et~al.}(2026{\natexlab{b}}){Soler-Terricabras}, {Romero-G{\'o}mez}, \& {Roca-F{\`a}brega}}]{soler-terricabras26a}
{Soler-Terricabras}, T., {Romero-G{\'o}mez}, M., \& {Roca-F{\`a}brega}, S. 2026{\natexlab{b}}, \aap, 710, A128

\bibitem[{{Soler-Terricabras} {et~al.}(2026{\natexlab{c}}){Soler-Terricabras}, {Romero-G{\'o}mez}, \& {Roca-F{\'a}brega}}]{soler-terricabras26b}
{Soler-Terricabras}, T., {Romero-G{\'o}mez}, M., \& {Roca-F{\'a}brega}, S. 2026{\natexlab{c}}, \aap, 711, A180

\bibitem[{{Taylor} \& {Cordes}(1993)}]{Taylor:1993}
{Taylor}, J.~H. \& {Cordes}, J.~M. 1993, \apj, 411, 674

\bibitem[{{Toomre}(1981)}]{Toomre:1981}
{Toomre}, A. 1981, in Structure and Evolution of Normal Galaxies, ed. S.~M. {Fall} \& D.~{Lynden-Bell}, 111--136

\bibitem[{{Vorobyov} \& {Theis}(2008)}]{Vorobyov:2008}
{Vorobyov}, E.~I. \& {Theis}, C. 2008, \mnras, 383, 817

\bibitem[{{Warfield} {et~al.}(2024){Warfield}, {Zinn}, {Schonhut-Stasik}, {Johnson}, {Pinsonneault}, {Johnson}, {Stello}, {Beaton}, {Elsworth}, {Garc{\'\i}a}, {Mathur}, {Mosser}, {Serenelli}, \& {Tayar}}]{2024AJ....167..208W}
{Warfield}, J.~T., {Zinn}, J.~C., {Schonhut-Stasik}, J., {et~al.} 2024, \aj, 167, 208

\bibitem[{{Weinberg}(1992)}]{Weinberg:1992}
{Weinberg}, M.~D. 1992, \apj, 384, 81

\bibitem[{{Westerhout}(1957)}]{Westerhout:1957}
{Westerhout}, G. 1957, \bain, 13, 201

\end{thebibliography}

\newpage

\appendix

\section{Velocity/Dispersion maps (Data)}
\begin{figure*}
\includegraphics[width=1.86\columnwidth]{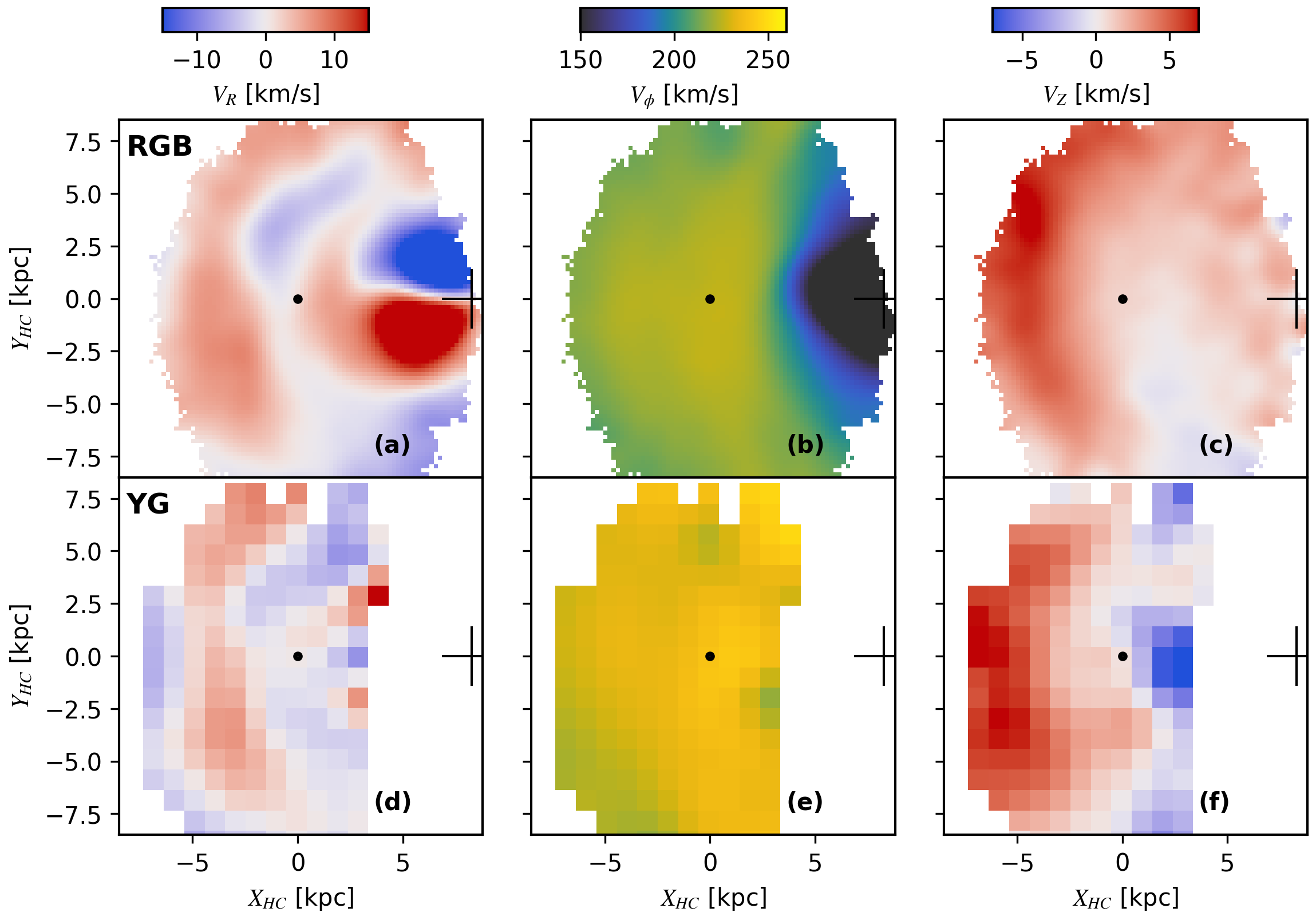} 
\includegraphics[width=1.86\columnwidth]{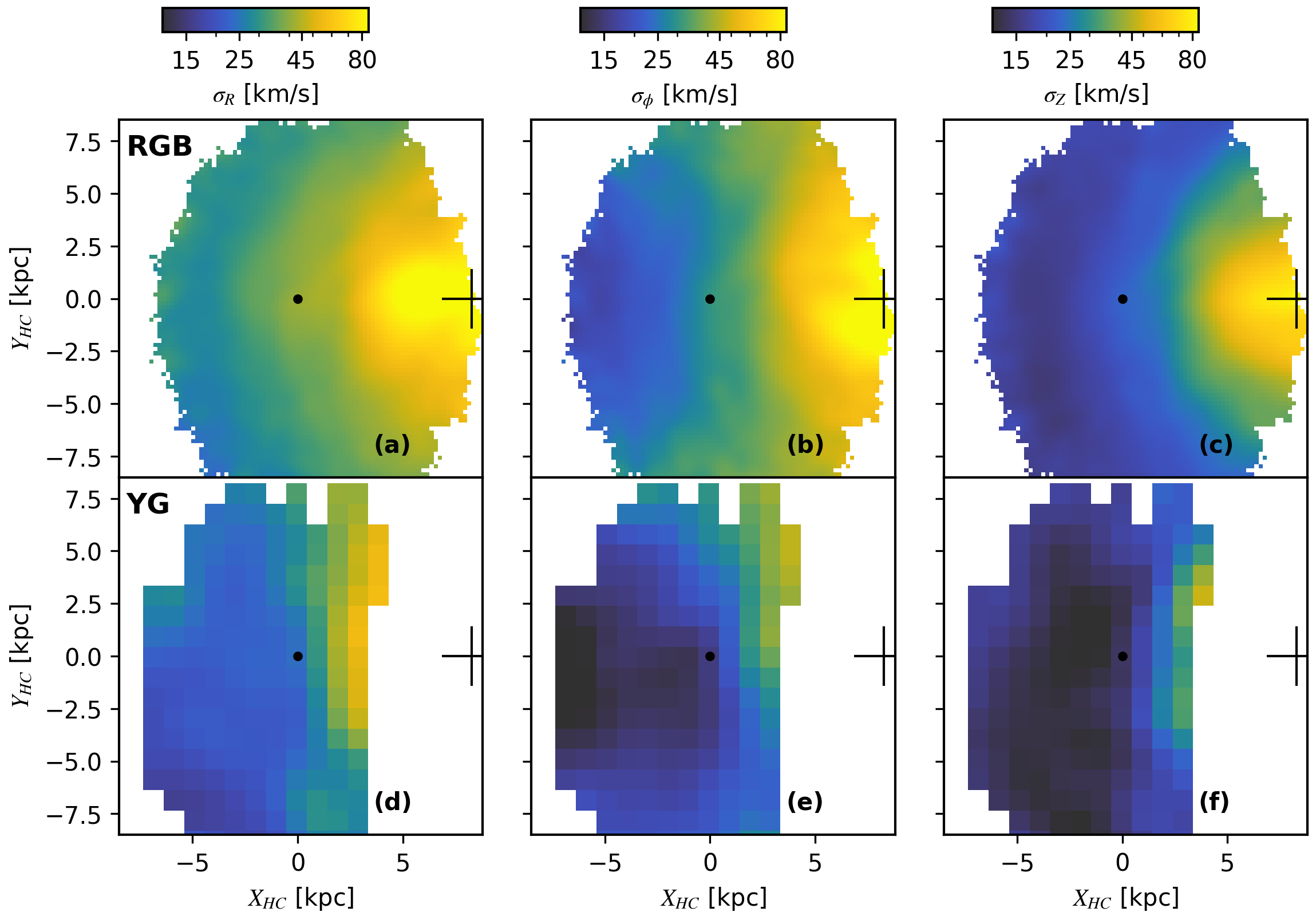} 
\caption{Velocity (top set) and velocity dispersion (bottom set) maps for the RGB and the YG populations. The locations of the Sun (black dot) and the Galactic center (black cross) are indicated.} \label{fig:sigvel_maps_app}
\end{figure*}

In \autoref{fig:sigvel_maps_app} we show the mean velocity and the mean velocity dispersion maps for the RGB and the YG populations. These are a direct output of the kinematic modelling described in Sec~\ref{sec_model}. While the RGB maps out both the inner (bar region) and outer disc, the YG are concentrated around 5 kpc from the Sun. 

\section{Anisotropy $\beta$}

\begin{figure*}
\includegraphics[width=2.\columnwidth]{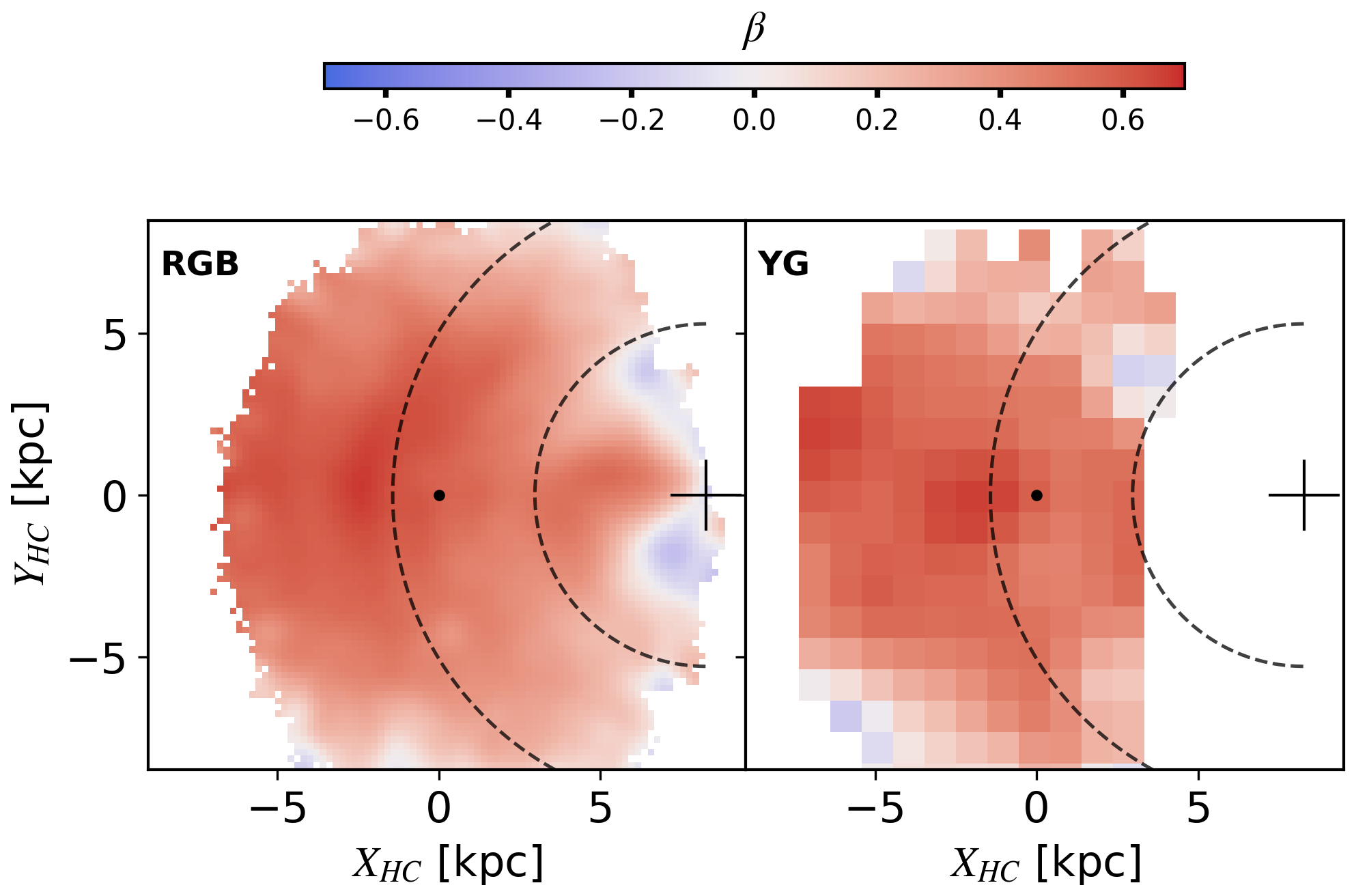}\caption
{Velocity anisotropy parameter ($\beta$) compared for the \rgb{} and \yg{} populations. The Galactic bar's resonances are marked with a black dashed line at \rgal = 5.3 kpc (CR) and \rgal = 9.7 kpc (OLR) respectively.} \label{fig:aniso_face_on_rgb_yg}
\end{figure*}

\autoref{fig:aniso_face_on_rgb_yg} shows the velocity anisotropy parameter ($\beta$) for the RGB and the YG populations discussed in Sec~\ref{sec:kinmaps}. The maps are overlaid with the Corotation radius and the Outer Lindblad resonance (OLR) of the galactic bar from GC23.

\section{Vertex Deviation Uncertainty}
\label{sec:vertdev_unc}
The uncertainty ($\epsilon_{l_v}$) in the vertex deviation is computed by error propagation following \cite{Roca-Fabrega:2014} with a small correction to the $a_4$ component listed below,
\begin{align}
\epsilon_{l_v} = a_4 \sqrt{b_1 + a_1 b_2 + b_3 \left[ \frac{\mu_{220}}{N} + a_2 \mu_{110}^2 + a_3 \mu_{200}\mu_{020} \right]} \\
a_1 = 2(N-1)^{-1} - 3N^{-1} \\
a_2 = (N-1)^{-1} - 2N^{-1} \\
a_3 = (N-1)^{-1} - N^{-1} \\
a_4 = (\mu_{110}(b_3 + 4))^{-1} \\
b_1 = (\mu_{400} + \mu_{040}) N^{-1} \\
b_2 = \mu_{200}^2 + \mu_{020}^2 \\
b_3 = (\mu_{200}^2 - \mu_{020}^2) \mu_{110}^{-2} 
\intertext{where,}
\mu_{110}=\rho_{R,\phi}\sigma_{R}\sigma_{\phi} \\
\mu_{200}= \sigma_{R}^{2} \\
\mu_{020}= \sigma_{\phi}^{2} \\
\mu_{220}= \left\langle (V_{R} - \bar{V}_{R})^{2} (V_{\phi} - \bar{V}_{\phi})^{2} \right\rangle \nonumber \\
\mu_{400}= \left\langle (V_{R} - \bar{V_R})^{4}\right\rangle  \\
\mu_{040}= \left\langle(V_{\phi} - \bar{V_\phi})^{4} \right\rangle 
\end{align}
Here $\epsilon_{l_v}$ is sensitive to both $N$ i.e., number of stars per pixel and the sphericity \sigratrad{} of the velocity ellipsoid as shown in Fig~\ref{fig:uncvertdev}.

\section{Velocity/Dispersion maps (Mock data)}
\label{sec:veldisp_mock}
\begin{figure*}
\includegraphics[width=2.\columnwidth]{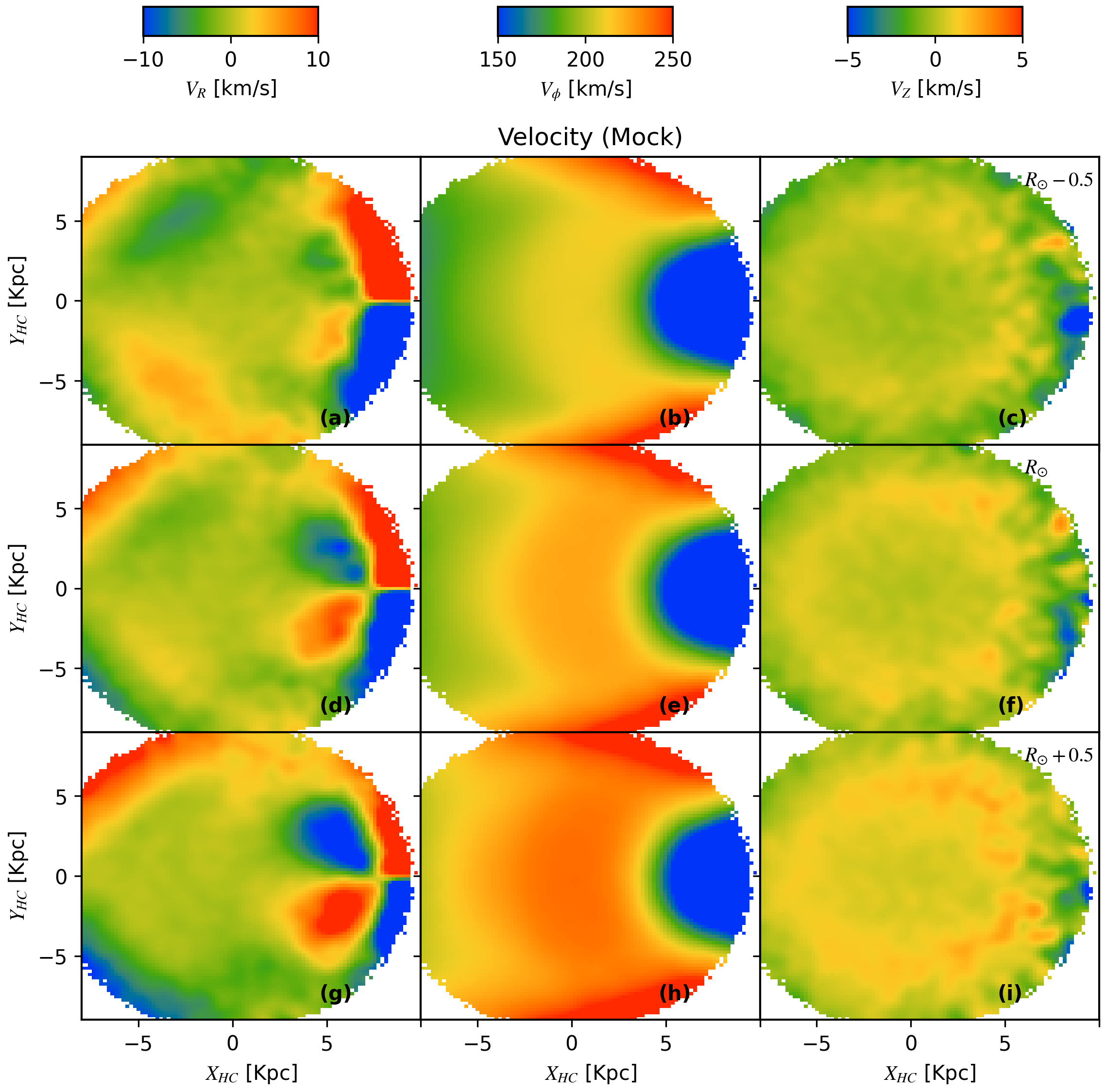} 
\caption{Velocity maps for the mock catalogue. Each row corresponds to a choice of \Rsun{} used for velocity transformations. The `true' mock was generated using the nominal \Rsun{}=8.277 kpc corresponding to the middle rows.} \label{fig:velmaps_mock}
\end{figure*}

\begin{figure*}
\includegraphics[width=2.\columnwidth]{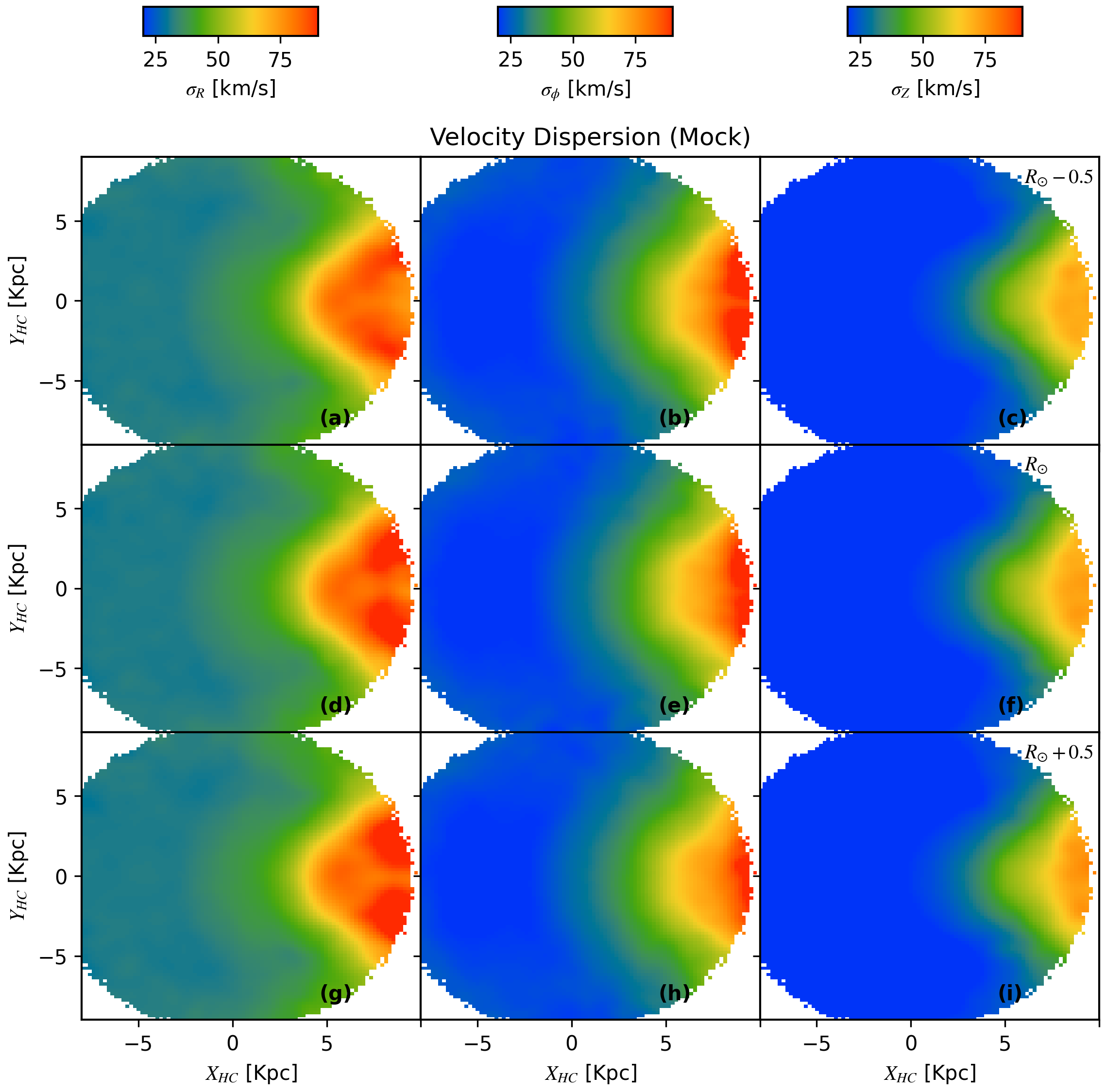} 
\caption{Velocity dispersion maps for the mock catalogue. Each row corresponds to a choice of \Rsun{} used for velocity transformations. The `true' mock was generated using the nominal \Rsun{}=8.277 kpc corresponding to the middle rows.} \label{fig:sigmaps_mock}
\end{figure*}

For the mock catalogue that we constructed to investigate the effects of distance uncertainties and systematics introduced by choosing an incorrect \Rsun{}, figures~\ref{fig:velmaps_mock} \& \ref{fig:sigmaps_mock} show the velocity and velocity dispersion maps, respectively. In both figures, the columns correspond to the three components (\vrgc{},\vphi,\vz) while the rows correspond to the \Rsun{} $-$ 0.5 kpc, \Rsun{}, and \Rsun{} $+$ 0.5 kpc cases. The `true' mock was generated using the nominal \Rsun{}=8.277 kpc corresponding to the middle rows.


\section{Offplane variation \lv{}}
\begin{figure*}
\includegraphics[width=2\columnwidth]{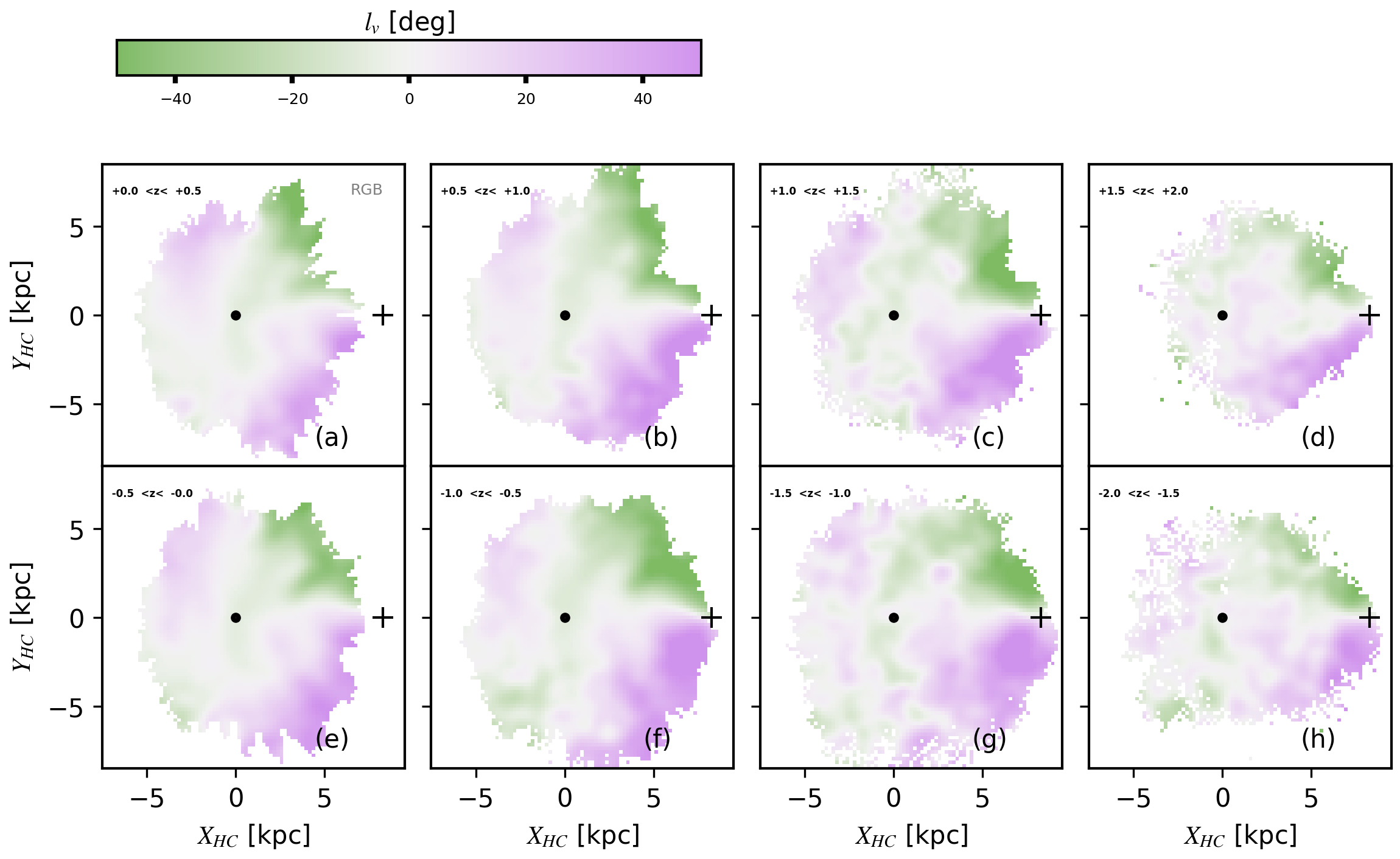} 
\caption{Vertex Deviation (\lv{}) face-on maps for the RGB sample shown for symmetric slices above and below the Galactic plane. The locations of the Sun (black dot) and the Galactic center (black cross) are indicated.} \label{fig:lv_Z}
\end{figure*}

\autoref{fig:lv_Z} shows the vertex deviation in symmetric $Z$ slices above and below the galactic plane.

\end{document}